\documentclass[letterpaper,11pt]{article}
\usepackage[DIV=12]{typearea}
\usepackage[T1]{fontenc}
\usepackage{lmodern}
\usepackage{dsfont}
\usepackage{amsmath,amssymb,mathtools,booktabs,array,longtable,microtype}
\usepackage{xspace}
\usepackage{nicefrac}
\usepackage[textsize=tiny, backgroundcolor=white]{todonotes}
\usepackage{caption}
\usepackage[normalem]{ulem}
\usepackage{tikz}
\usetikzlibrary{arrows.meta,positioning,fit,backgrounds}

\usepackage{xcolor}
\definecolor{darkgreen}{HTML}{109930}
\usepackage[pdftex,hidelinks,colorlinks=true,citecolor=darkgreen]{hyperref}
\hypersetup{
    pdftitle = {The MSSM from an indecomposable crystal-quasicrystal heterotic orbifold},
    pdfauthor = {Liu, Ramos-Sanchez}
}

\newcommand{\ZZ}{\mathds Z}
\newcommand{\QQ}{\mathds Q}
\newcommand{\RR}{\mathds R}

\newcommand{\Tr}{\operatorname{Tr}}
\newcommand{\rank}{\operatorname{rank}}
\newcommand{\cH}{\mathcal H}
\newcommand{\e}{\mathrm e}
\newcommand{\ii}{\mathrm i}
\newcommand{\VEV}[1]{\ensuremath{\langle{#1}\rangle}}
\newcommand{\rep}[1]{\ensuremath{\boldsymbol{#1}}}
\newcommand{\crep}[1]{\ensuremath{\overline{\boldsymbol{#1}}}}
\newcommand{\Z}[1]{\ensuremath{\mathds{Z}_{#1}}} 
\newcommand{\SO}[1]{\ensuremath{\mathrm{SO}(#1)}}
\newcommand{\SU}[1]{\ensuremath{\mathrm{SU}(#1)}}
\newcommand{\SL}[1]{\ensuremath{\mathrm{SL}(#1)}}

\newcommand{\U}[1]{\ensuremath{\mathrm{U}(#1)}}
\newcommand{\E}[1]{\ensuremath{\mathrm{E}_{#1}}}
\newcommand{\dd}{\mathrm{d}}
\newcommand{\I}{\mathrm{i}}
\newcommand{\Id}{\mathds{1}}

\newcommand{\CP}{\ensuremath{\mathcal{CP}}\xspace}

\newcommand{\x}{\ensuremath{\times}}

\usepackage{cleveref}
\crefname{appendix}{Appendix}{Appendices}\Crefname{appendix}{Appendix}{Appendices}

\everydisplay\expandafter{\the\everydisplay\thickmuskip=11mu plus 5mu}
\makeatletter
\g@addto@macro\bfseries{\boldmath}
\makeatother

\begin{document}

\hypersetup{pageanchor=false}\begin{titlepage}
\vspace*{1.0cm}
\begin{center}
{\Large\textbf{\boldmath 
The MSSM from an indecomposable\\[3mm] crystal--quasicrystal heterotic orbifold
}
\unboldmath}

\vspace{1cm}
\textbf{Xiang-Gan Liu\footnote{\texttt{xgliu@fisica.unam.mx}}}
and
\textbf{Sa\'ul Ramos-S\'anchez\footnote{\texttt{ramos@fisica.unam.mx}}}
\\[5mm]
\textit{\small Instituto de F\'isica, Universidad Nacional Aut\'onoma de M\'exico, Cd.~de M\'exico,\\ C.P.~04510, M\'exico}
\end{center}

\vspace{1cm}

\vspace*{1.0cm}

\begin{abstract}
We introduce a new type of four-dimensional $\mathcal N=1$ heterotic orbifold, in which a crystal and a quasicrystal are glued into a single, indecomposable Narain lattice. We use a $\Z{16}$ twist that freezes all untwisted Narain moduli while preserving a discrete modular $R$-symmetry and $\mathcal{CP}$. A scan of pure gauge shifts yields $121$ MSSM-like models with three generations, a non-anomalous hypercharge with standard normalization, and exotic matter that is vector-like under the Standard Model gauge group. In eleven of them, every color and hidden singlet carries integer electric charge at all string mass levels. We study one of these models in detail, going beyond its massless spectrum. Along three flat directions, a symmetry of the right-movers forces a vanishing row in the up-type Yukawa matrix, and an exactly computed coupling either gives mass to a pair of weak doublets or generically restores the asymptotic freedom of QCD. After the hidden $\SU4^2$ breaks to $\mathrm{USp}(4)$, all exotics can in principle be decoupled in two alternative ways: through polynomial $F$-term cancellations among hierarchical vacuum expectation values or, if $F$-flatness holds term by term, by confining the sixteen remaining fractionally charged components into integrally charged bound states of the asymptotically free $\mathrm{USp}(4)$. In both cases, the exotic masses depend on higher-point couplings that remain to be computed.
\end{abstract}
\end{titlepage}\hypersetup{pageanchor=true}
\newpage

\section{Introduction}
\label{sec:intro}

Asymmetric orbifolds allow the left- and right-moving coordinates of a
string to transform differently under the point group
\cite{Narain:1986qm,GrootNibbelink:2017luf}. At rational points of the
Narain moduli space, enhanced gauge symmetries have been used to construct
four-dimensional heterotic models with three generations
\cite{Beye:2013ola,Beye:2016cuy}. At the other extreme, a lattice rotation
can have an irrational trace on each chiral subspace. Such rotations
underlie quasicrystalline compactifications
\cite{Harvey:1987da,Baykara:2024vss}. Recent applications of asymmetric
orbifolds include flavor structure \cite{Liu:2026ibz}, tachyon-free nonsupersymmetric
strings, rank reduction and string islands \cite{Baykara:2024tjr,Aldazabal:2025zht,Baykara:2025wlj,Aldazabal:2026hix}.
They have also renewed interest in the relation between level matching
and worldsheet anomalies~\cite{Cheng:2026abk,Tartaglia:2026ipk}.

What happens if a crystal and a quasicrystal occupy different planes of the same compactification? This question has been partially addressed in Ref.~\cite{Baykara:2024vss}, where some type-II examples combine a quasicrystalline background with a rational torus. In these examples, however, the two blocks are independent: every allowed string momentum is the sum of an allowed momentum on each block, so that each block can be analyzed on its own. A richer possibility is to glue the two blocks into a single, indecomposable Narain lattice, much as the $\E8$ root lattice is obtained by adding a spinor class to the $D_8$ root lattice. A string momentum can then consist of two pieces that are not allowed separately, but only together, because their fractional parts on the two blocks must match. As a consequence, even a rotation confined to the rational plane is constrained by the quasicrystalline block. In this work, we construct such a glued heterotic background and show that it can accommodate the spectrum of the MSSM.

Such a glued geometry is not just a curiosity: it arises naturally once one asks for a twist of larger order than geometry allows. A rotation that maps a lattice to itself is constrained, as in the familiar crystallographic restriction. If it has e.g.\ order sixteen, its eigenvalues must include all eight phases $\e^{2\pi\I n/16}$ with odd $n$, which requires eight real dimensions. Hence, no rotation of the six-torus has order sixteen, and there is no symmetric \Z{16} orbifold. Yet in a Narain lattice left- and right-movers can be rotated independently, and the eight phases fit on a block with four left- and four right-moving dimensions, on which the twist acts as in a quasicrystal. What remains is one complex plane on each side, which can be rational. There, the twist rotates the right-movers by a quarter-turn, which completes the supersymmetry condition, and leaves the left-movers untouched, so that two orthogonal roots give a pair of level-one \SU2 current algebras. No rational two-torus on its own admits such a one-sided quarter-turn, as we show in \Cref{sec:orbifolds}. The quasicrystalline block must compensate. So, unlike in Ref.~\cite{Baykara:2024vss}, the two blocks cannot form a direct product and are necessarily glued.

This rigidity is welcome. Untwisted moduli are a familiar problem of orbifold compactifications, because they must be stabilized by additional dynamics, and here the \Z{16} twist freezes all of them. One might expect that frozen moduli leave no modular symmetry behind to constrain the couplings. In our geometry, however, a remnant survives, and it is a direct consequence of the gluing: a rotation of the right-moving plane that acts trivially on the quasicrystalline block must exchange the two left-moving gauge factors, and it acts as a discrete modular $R$-symmetry. Together with \CP and the usual point-group selection rule, it constrains the couplings of the matter fields~\cite{Nilles:2020kgo,Baur:2024qzy,Liu:2026ibz}.

Does such a rigid compactification leave room for the Standard Model (SM)? Our first goal is a spectrum with three generations of quarks and leptons, a non-anomalous hypercharge with standard normalization, and no chiral exotics. As we shall see, a quick scan of the gauge embeddings compatible with the lattice and the twist yields 121 such models. In all of them, the additional matter, including states with fractional electric charge, is vector-like under the SM gauge group $G_{\rm SM}:=\SU3_C\x\SU2_L\x\U1_Y$, so it can in principle become massive. We study one of these models in detail, chosen because its lattice ties the fractional electric charges to the hidden gauge groups.

A vector-like spectrum is only the starting point: the exotic states must actually decouple. This requires vacuum expectation values (VEVs) of SM singlets that cancel the Fayet--Iliopoulos (FI) term while preserving supersymmetry, i.e.\ directions that are both $D$- and $F$-flat. Along such directions, mass terms for the exotics arise only if the string selection rules allow them, and here the gluing plays a decisive role. A right-moving current that lives on the rational plane acts on the twisted strings, and its Ward identity forbids certain mass terms. A coupling of three twisted states that this current allows can be computed exactly, by factorizing a four-point function, and it decides whether extra weak doublets become massive and whether QCD becomes asymptotically free. We will see that, once the ``hidden'' gauge group breaks, all exotics can, in principle, be decoupled in one of two ways. If $F$-flatness is achieved through cancellations among hierarchical VEVs, the selection rules allow mass terms for every exotic. If instead $F$-flatness holds term by term, a few fractionally charged states remain massless, and their fate is decided by the strong dynamics of the remnant hidden gauge symmetry, which can confine them into integrally charged bound states.

The remainder of the paper is organized as follows. \Cref{sec:mixed} develops the mixed crystal--quasicrystal Narain
construction, and \Cref{sec:orbifolds} builds on it a new
supersymmetric, modular-invariant $\Z{16}$ orbifold.
\Cref{sec:massless} scans admissible gauge shifts, selects our three-generation benchmark
model, and describes its spectrum. \Cref{sec:vacua} studies how its vector-like
exotics decouple along flat directions and which quark Yukawa textures
result. We give our concluding remarks in \Cref{sec:discussion}. The worldsheet computations 
behind our results, such as modular invariance, selection rules and a 
three-point coupling, are collected in \Cref{app:modular,app:flavor,app:sew}, 
and the complete massless spectrum is listed in \Cref{app:spectra}.

\section{Crystals and quasicrystals on a Narain lattice}
\label{sec:mixed}

For the \E8\x\E8 heterotic string compactified on a six-torus without Wilson lines, the momentum lattice splits as $\Gamma_{22,6}=\E8\oplus\E8\oplus\Lambda$. The two \E8 factors describe the left-moving gauge degrees of freedom, while $\Lambda=\Gamma_{6,6}$ contains the momenta and windings on the torus. The lattice $\Lambda$ is even and self-dual, of signature $(6,6)$, and unique up to isometry. In the basis of windings and momenta, its metric reads
\begin{equation}\label{eq:eta}
    \widehat\eta=\begin{pmatrix}0&\Id_6\\\Id_6&0\end{pmatrix}\,.
\end{equation}
A choice of constant background metric and Kalb--Ramond field $x:=(G,B)$ on the torus determines how each lattice vector splits into left- and right-moving momenta, that is, an orthogonal decomposition $\Gamma_{6,6}\otimes\RR=V_+\oplus V_-$. We call the lattice together with this splitting a \emph{polarized} Narain lattice. T-dualities are the lattice automorphisms $\mathrm{O}_{\widehat\eta}(6,6;\ZZ)$; those that preserve the splitting, and hence leave the background $x$ invariant, form a finite group $F_x$, which we call the \emph{polarized stabilizer}. Its elements are the symmetries of the string at the point $x$ that are available for orbifolding.

The purely chiral integral sublattices and their ranks,
\begin{equation}\label{eq:rational-ranks}
 L_\pm := \Lambda\cap V_\pm\qquad \text{and}\qquad
 r_\pm := \rank L_\pm\,,
\end{equation}
are T-duality invariants. Note that, while $\dim V_\pm=6$ for every background, $L_\pm$ contains only the lattice vectors that are purely left- or right-moving, so $r_\pm$ can take any value from $0$ to $6$. Using these elements, we distinguish three classes of six-dimensional backgrounds:
\begin{itemize}
 \item \textbf{Class~A (rational, $(r_+,r_-)=(6,6)$).} $L_\pm$ span
        the chiral six-planes, every element of $F_x$ acts integrally on
        both, and both chiral traces are integers. Norm-two vectors in $L_+$
        enhance the gauge algebra. The enhanced-symmetry points of
        three-generation heterotic models are of this
        type~\cite{Narain:1986qm,Beye:2013ola,Beye:2016cuy}.
 \item \textbf{Class~B (purely non-rational, $(r_+,r_-)=(0,0)$).}
        This class contains the quasicrystalline backgrounds  \cite{Harvey:1987da,Baykara:2024vss}. An integral isometry can
        have an irrational chiral trace, which excludes a geometric duality
        frame for it. There are no purely chiral roots, so surviving internal
        Cartan currents come only from invariant left-moving oscillators.
 \item \textbf{Class~C (mixed, all other $(r_+,r_-)$).} A nonzero 
        rational chiral subspace $\mathcal{U} := (L_+\oplus L_-)\otimes\QQ$ coexists
        with the non-rational lattice $K := \Lambda\cap \mathcal{U}^\perp$. We speak of a \emph{mixed crystal--quasicrystal} background when, in addition, the twist has an irrational chiral trace on $K$. The background of \Cref{sec:orbifolds} is of this type: the twist on $K$ gives the irrational trace, the roots of $L_+$ give internal gauge currents, and the rotation of $L_-$ completes the right-moving supersymmetry condition.
\end{itemize}
As a simple one-dimensional illustration, compactifying on a circle of radius $R$, we have $(r_+,r_-)=(1,1)$ when $R^2$ is rational (Class~A) and $(0,0)$ for irrational $R^2$ (Class~B). In this case, Class~C is not possible because we have only one dimension.

In a Class~C background, the rational and non-rational directions are orthogonal, and every element of $F_x$ preserves both the rational sublattice $\Lambda\cap \mathcal{U}$ and its orthogonal complement $K$. This does not mean that $\Lambda$ is simply their direct sum. 
$\Lambda$ may contain vectors $p=p_K+p_{\mathcal{U}}$ whose two pieces are fractional, so that neither $p_K$ nor $p_{\mathcal{U}}$ is an allowed momentum on its own. Such glue vectors are familiar from the \E8 lattice, which contains the spinor weights of \SO{16} besides its roots. The possible fractional parts of each block, counted modulo its integer vectors, form a finite group, the discriminant group $K^*/K$ or $(\Lambda\cap \mathcal{U})^*/(\Lambda\cap \mathcal{U})$, and $\Lambda$ is obtained from $K\perp(\Lambda\cap \mathcal{U})$ by adding glue vectors whose fractional parts on the two blocks are matched. For $\Lambda$ to be even and self-dual, these glue vectors must have even norm and integer inner products among themselves, and every fractional part of $K$ must be used exactly once. We call the polarized lattice \emph{indecomposable} when it cannot be written as an orthogonal direct sum of two such lattices compatible with the left-right splitting. The gluing has two physical consequences: it decides which pairs of rotations on $K$ and $\mathcal{U}$ combine into a symmetry of $\Lambda$, as for the one-sided rotation discussed in the introduction, and it changes which momenta, and hence which zero modes, contribute to the orbifold partition function.

The left-right splitting also determines which moduli survive an orbifold. A deformation of the constant background $(G,B)$ corresponds to a marginal operator $\partial X_L\,\bar\partial X_R$, which pairs a left-moving with a right-moving direction. It survives the orbifold only if both directions are rotated by the same phase. Hence, if the twist has no common eigenvalue on $V_+$ and $V_-$, all untwisted moduli of the torus are frozen. If, in addition, no right-moving direction is left invariant, the Wilson-line moduli are projected out as well.

\section{A heterotic \texorpdfstring{$\Z{16}$}{Z16} orbifold model on a mixed lattice}
\label{sec:orbifolds}

\subsection{The lattice and its order-sixteen twist}

\begin{figure}[h!]
\centering
\begin{tikzpicture}[
 >=Stealth,
 block/.style={draw=black!75, rounded corners=3pt, align=center,
               inner sep=6pt, font=\small, minimum height=1.35cm},
 qblock/.style={block, fill=blue!6},
 rblock/.style={block, fill=teal!6},
 gbox/.style={draw=black!60, dashed, rounded corners=4pt, inner sep=9pt},
 glue/.style={font=\footnotesize\bfseries, fill=white, inner sep=2.5pt}
]
 \node[qblock, text width=5.2cm] (K) at (0,0) {%
   \textbf{Quasicrystalline block $K$}\\[2pt]
   signature $(4,4)$,\quad $\Phi_{16}(X)=X^8+1$\\[2pt]
   $v_L^{(K)}=\tfrac{1}{16}(1,5)$,\quad $v_R^{(K)}=\tfrac{1}{16}(3,-7)$\\[2pt]
   {\footnotesize disjoint primitive chiral eigenvalues}
 };
 \node[rblock, text width=6.5cm] (Lp) at (9.1,1.6) {%
   \textbf{Left rational $L_+\simeq A_1^2$}\\[1pt]
   signature $(2,0)$,\quad $v_L^{(+)}=0$\\[1pt]
   {\footnotesize $\Rightarrow$ $\SU2_+\times\SU2'_+$ currents}
 };
 \node[rblock, text width=6.5cm] (Lm) at (9.1,-1.6) {%
   \textbf{Right rational $L_-\simeq A_1(-1)^2$}\\[1pt]
   signature $(0,2)$,\quad $v_R^{(-)}=\tfrac{4}{16}$ (quarter turn)\\[1pt]
   {\footnotesize this rotation ensures $\sum_i v_{R,i}=0$}
 };
 \begin{scope}[on background layer]
  \node[gbox, fit=(Lp)(Lm), label={[font=\footnotesize\bfseries]above:{Rational sector $\Lambda\cap \mathcal{U}$}}] (Ubox) {};
 \end{scope}
 \draw[thick, <->] (Lp.south) -- (Lm.north)
   node[midway, glue, inner sep=1pt] {index-$2$ gluing};
 \draw[very thick, <->] (K.east) -- (K.east -| Ubox.west)
   node[midway, above=4pt, font=\footnotesize\bfseries] {index-$4$ gluing}
   node[midway, below=4pt, font=\footnotesize] {(total index $8$)};
\end{tikzpicture}
\caption{The indecomposable Class~C background  $x_{\rm mix}$. The
$(4,4)$ quasicrystalline block $K$ is glued with index four to the
rational sector $\Lambda\cap \mathcal{U}$, itself an index-two gluing of $L_+$
and $L_-$. Altogether $K\perp L_+\perp L_-$ has index eight in $\Lambda$.}
\label{fig:mixed-gluing}
\end{figure}
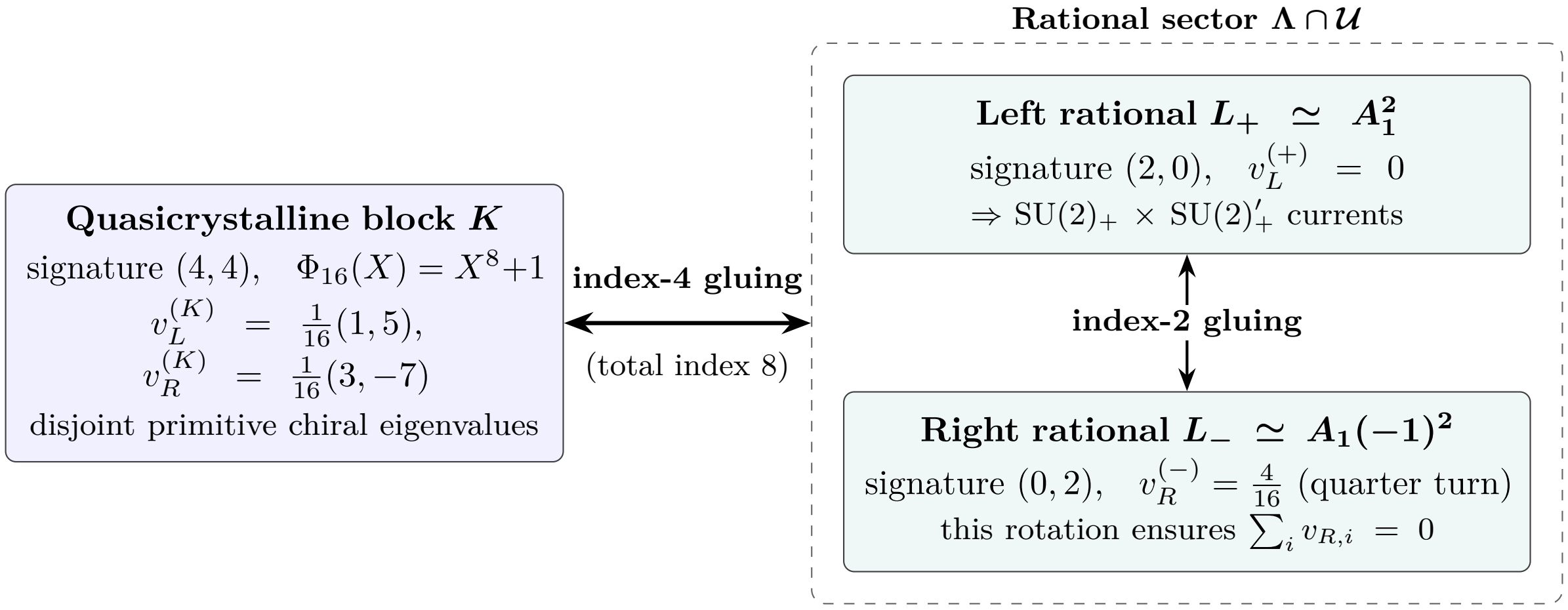

We work at $\alpha'=1$. The background $x_{\rm mix}$ is an
indecomposable Class~C lattice with $(r_+,r_-)=(2,2)$, chiral root
lattices $L_+\simeq A_1^2$ and $L_-\simeq A_1(-1)^2$, and a
quasicrystalline complement $K$ of signature $(4,4)$. Each of the
three summands has discriminant of order four, so by unimodularity
$K\perp L_+\perp L_-$ has index $\sqrt{4^3}=8$ in $\Lambda$. The
rational lattice $\Lambda\cap \mathcal{U}$ contains $L_+\perp L_-$ with index
two, and the remaining index four glues $K$ to $\Lambda\cap \mathcal{U}$
(see \Cref{fig:mixed-gluing}).

Hats denote matrices in the integral Narain basis. In the winding--momentum coordinates with the Narain metric~\eqref{eq:eta}, the generalized metric is
\begin{equation}
   \cH=\begin{pmatrix}G-BG^{-1}B&BG^{-1}\\-G^{-1}B&G^{-1}\end{pmatrix}\,.
\end{equation}
Defining $t := \sqrt{2+\sqrt2}$, $c := t-t^3/4$ and $\beta := 1/2-t^2/4$,
the background is given by the $\mathds T^6$ metric and antisymmetric Kalb--Ramond field
\begin{subequations}\label{eq:C053GB}
\begin{align}
 G &= \operatorname{diag}\!\left(
 \begin{pmatrix}
 t^3/2-5t/4&t^3/2-7t/4&-c\\
 t^3/2-7t/4&t^3/2-5t/4&c\\
 -c&c&t/2
 \end{pmatrix},
 \begin{pmatrix}
 c+1/2&-c&-c\\ -c&c+1/2&c-1/2\\ -c&c-1/2&c+1/2
 \end{pmatrix}\right),
 \end{align}
 \begin{align}
 B &=
 \begin{pmatrix}
 0&0&0&\beta&-\beta&-\beta\\
 0&0&0&\beta&-\beta&-\beta\\
 0&0&0&-1/2&1/2&1/2\\
 -\beta&-\beta&1/2&0&1/2&1/2\\
 \beta&\beta&-1/2&-1/2&0&0\\
 \beta&\beta&-1/2&-1/2&0&0
 \end{pmatrix}.
\end{align}
\end{subequations}
The generator of $\mathcal P=\langle\widehat\Theta\rangle\cong\Z{16}$ is given by
\begin{subequations}
\begin{equation}
\label{eq:c053g}
 \setlength{\arraycolsep}{2.2pt}
 \widehat\Theta=\left(\begin{array}{rrrrrrrrrrrr}
 0&0&0&0&0&0&0&1&-1&0&0&0\\
 0&0&0&0&0&0&-1&0&0&0&0&0\\
 0&0&0&0&0&0&0&1&0&0&0&0\\
 0&0&0&1&-1&0&0&0&0&1&1&0\\
 0&0&0&1&0&0&0&0&0&0&1&0\\
 0&0&0&1&-1&0&0&0&0&1&1&1\\
 0&0&-1&0&0&0&0&0&0&0&0&0\\
 -1&0&0&0&0&0&0&0&0&0&0&0\\
 0&1&1&1&0&0&0&0&0&0&1&1\\
 0&0&0&2&-1&-1&0&1&0&1&1&1\\
 0&0&0&-1&1&0&0&-1&0&0&0&0\\
 0&0&0&-1&1&1&0&-1&0&-1&-1&0
 \end{array}\right),
\end{equation}
and satisfies
\begin{equation}
\label{eq:conditionsOnTheta}
 \widehat\Theta^{16}=\Id_{12}\,,\qquad
 \widehat\Theta^T\widehat\eta\,\widehat\Theta=\widehat\eta\,,\qquad
 \widehat\Theta^T\cH\,\widehat\Theta=\cH\,.
\end{equation}
\end{subequations}
The action of this matrix is easier to see in a basis adapted to
the two blocks. Let $\widehat e_i$ be the integral winding--momentum basis.
The two left and two right roots can be chosen as
\begin{equation}
\label{eq:roots8}
\begin{aligned}
 \alpha^+_1&=-\widehat e_4-\widehat e_5-\widehat e_{10}+\widehat e_{12}\,,\qquad&\alpha^+_2&=-\widehat e_4-\widehat e_6-\widehat e_{10}+\widehat e_{11}\,,\\
 \alpha^-_0&=-\widehat e_4-\widehat e_5+\widehat e_{11}\,,&\alpha^-_1&=-\widehat e_4-\widehat e_6+\widehat e_{12}\,.
\end{aligned}
\end{equation}
The twist fixes $\alpha^+_1,\alpha^+_2$ and takes $\alpha^-_1\mapsto \alpha^-_0\mapsto-\alpha^-_1$.
On $K$ it has characteristic polynomial $\Phi_{16}(X)=X^8+1$.

One can now see the gluing of \Cref{fig:mixed-gluing} directly.
The first step adjoins $\widehat e_{10}=(\alpha^-_0+\alpha^-_1-\alpha^+_1-\alpha^+_2)/2$.
For the second, put $p_K^{(1)}=\widehat e_5+\widehat e_6+\widehat e_{10}$ and
$p_K^{(2)}=\widehat e_{11}+\widehat e_{12}-\widehat e_{10}$ in $K$. Two more integral vectors are
\begin{equation}
\label{eq:glue8}
  \widehat e_5=\tfrac12(p_K^{(1)}+\alpha^+_2-\alpha^-_0)\,,\qquad
  \widehat e_{11}=\tfrac12(p_K^{(2)}-\alpha^+_1+\alpha^-_0)\,.
\end{equation}
Their projections on $K$ represent the two generators of $K^*/K$.
In fact, $\widehat\Theta p_K^{(1)}=p_K^{(2)}$ and $\widehat\Theta p_K^{(2)}=p_K^{(1)}+2\widehat e_9$.
The twist interchanges these classes, just as the quarter-turn
interchanges the corresponding rational classes. Without $K$, this would
be impossible: if $\Lambda\cap \mathcal{U}$ were self-dual on its own, a quarter-turn
of $L_-$ that fixes $L_+$ would act trivially on $L_-^*/L_-$. The order of
this group would then divide two, but no even lattice of rank two has this
property. The two blocks are thus necessarily glued. If we instead leave
$K$ fixed, the same quarter-turn must be accompanied by the exchange
$\alpha^+_1\leftrightarrow\alpha^+_2$. This is the modular rotation of \Cref{app:flavor}.
Enumerating the polarized stabilizer gives $|F_x|=1024$. An
orthogonal polarized direct summand of $\Lambda$ would define a sign
involution $\widehat\sigma\in F_x$ with $(\Id_{12}-\widehat\sigma)/2$
integral. Apart from $\pm \Id_{12}$ no such involution exists, so the
polarized lattice is indecomposable.

In complexified chiral coordinates the twist vectors can be chosen as
\begin{equation}
\label{eq:C053twists}
  v_L=\tfrac1{16}(1,5,0)\,,\qquad 
  v_R=\tfrac1{16}(3,4,-7)\,,
\end{equation}
where the entry $4/16$ is the quarter-turn on $L_-$. Two properties follow at once:
\begin{itemize}
 \item \textbf{Non-geometricity.} The right-moving trace,
 \begin{equation}\label{eq:righttrace}
  \Tr_{V_-}\widehat\Theta = 2\cos(3\pi/8)+2\cos(7\pi/8)
                          =\sqrt{2-\sqrt2}-\sqrt{2+\sqrt2}\,,
 \end{equation}
 is irrational, whereas a geometric torus symmetry acts integrally on
 the winding lattice and has integer trace on right-moving
 oscillators. No duality frame makes $\widehat\Theta$ geometric.
 \item \textbf{Exact $\mathcal N=1$ supersymmetry.} The untwisted
 gravitino pairs the invariant oscillator $\alpha_{-1}^\mu$ with a
 right-moving Ramond ground state. Since $\sum_iv_{R,i}=0$, the four
 internal spin weights of fixed chirality carry phases $1$ and
 $e(\pm v_{R,i})$, with $e(x):=\e^{2\pi\I x}$, and since every $v_{R,i}\neq0\bmod1$ exactly one
 is invariant. Twisted gravitini would need $\alpha^\mu_{-1}$ on top
 of a positive left-moving vacuum energy $\delta_L(a)>0$ (defined in the next subsection), so none is
 massless.
\end{itemize}

The twist freezes the moduli by the mechanism described in \Cref{sec:mixed}. On $K$, the left-movers are rotated by the phases $\e^{\pm2\pi\I/16}$ and $\e^{\pm10\pi\I/16}$, the right-movers by $\e^{\pm6\pi\I/16}$ and $\e^{\pm14\pi\I/16}$. On the rational plane, the left-movers are not rotated, while the right-movers are rotated by a quarter-turn, $\e^{\pm\pi\I/2}$. The two chiral spectra therefore have no eigenvalue in common, and no right-moving direction is fixed. This projects out all $36$
untwisted metric and $B$-field deformations and all $96$ Cartan
Wilson lines. The order of the twist matters here. Its square alone
would leave four metric and $B$-field deformations.

\subsection{Gauge embedding, cocycle lift, and level matching}

We use $x_{\rm mix}$ for the background and call Model 1 the benchmark gauge embedding that we define here and that will be used in \Cref{sec:scan}. The point group acts on each $\E8$ by a shift and has no translation on $\Lambda$. In orthonormal coordinates, the shift embedding of Model 1 is given by
\begin{equation}
\label{eq:shifts}
  16V_1=(0,0,1,1,1,2,3,12)\,,\qquad
  16V_2=\tfrac12(-1,1,1,1,3,3,3,29)\,.
\end{equation}
With $V := (V_1,V_2)$ and $\mathbf v_R := (0,v_R)$ for the bosonized
light-cone fermions, $16V\in \E8\oplus \E8$ and $16\mathbf v_R\in D_4$,
so the gauge and spin actions have order sixteen, and
\begin{equation}
\label{eq:delta}
  \Delta := V^2-\mathbf v_R^2=\frac{160+218-74}{16^2}=\frac{19}{16}\,.
\end{equation}

Since $\widehat\Theta$ has even order, its vertex-operator lift could
have order $32$ \cite{Aoki:2004sm,Harvey:2017rko}. With the lattice cocycle
$\epsilon(p,p')=(-1)^{p^T\widehat\eta_{<}p'}$, $\widehat\eta_{<}$ the strictly lower-triangular part
of $\widehat\eta$, the lift
$\widetilde\Theta|p\rangle=(-1)^{q_\Theta(p)}|\widehat\Theta p\rangle$
has
\begin{align}
\label{eq:lift}
 q_\Theta(p)={}&p_1p_7+p_2p_8+p_3p_9 +p_4(p_5+p_8+p_{10}+p_{12})
       {}+p_5(p_{11}+p_{12})+p_6p_{12}\nonumber\\
      &{}+p_8(p_{11}+p_{12})+p_{10}p_{12}+p_{11}p_{12}+p_{11}+p_{12}\bmod 2\,,
\end{align}
whose polarization reproduces the coboundary
$\widehat\Theta^T\widehat\eta_{<}\widehat\Theta-\widehat\eta_{<}\bmod2$. 
The accumulated sign
$\sum_{j=0}^{15}q_\Theta(\widehat\Theta^jp)$ is a linear character on
$\Lambda$ that vanishes on a basis, so $\widetilde\Theta^{16}=+1$.
Likewise, the lift of $\widehat\Theta^{\nu}$, $\nu\in\{1,2,4,8\}$, has
trivial sign on its fixed lattice $I_{\nu} := \Lambda^{\widehat\Theta^{\nu}}$,
and every other power is an odd power of one of these. Untwisted
insertions therefore give no cocycle phase on fixed momenta, and all
roots of $L_+$ survive.

Defining $\{x\}:=x-\lfloor x\rfloor$, twisted vacuum energies
$\delta_\chi(a):=\frac12\sum_i\{av_{\chi,i}\}(1-\{av_{\chi,i}\})$ for
$\chi\in\{L,R\}$, and sector order $N_a:=16/\gcd(16,a)$, the
oscillator and shift part of level matching,
\begin{equation}
  N_a\!\left[\delta_L(a)-\delta_R(a)+\tfrac12 a^2\Delta\right] \in\ZZ \,,
 \label{eq:lm}
\end{equation}
holds for all nonzero twists. For $a=1,\ldots,15$, the values of the left-hand side are
\[
\left(7,18,82,38,238,170,465,76,769,474,1150,342,1602,930,2135 \right)\,.
\]
 The zero-mode part follows from the modular closure
of the fixed-lattice traces below. The fixed lattice of every
nontrivial power has a discriminant of order four, and the
uninserted ground-state multiplicities
$D_a=\sqrt{\det'(\Id_{12}-\widehat\Theta^a)/|I_a^*/I_a|}$, with
$\det'$ the determinant on the moving subspace, are listed in \Cref{tab:fixed}.

\begin{table}[t!]
\centering\small
\caption{Fixed lattices and uninserted twisted ground-state
multiplicities. Each row covers all powers of the same order.}
\label{tab:fixed}
\begin{tabular}{lrrrr}\toprule
Representative & Signature of $I_a$ & $|I_a^*/I_a|$
 & $\det{}'(\Id_{12}-\widehat\Theta^a)$ & $D_a$\\\midrule
$\widehat\Theta$   & $(2,0)$ & 4 & 4   & 1\\
$\widehat\Theta^2$ & $(2,0)$ & 4 & 16  & 2\\
$\widehat\Theta^4$ & $(2,2)$ & 4 & 16  & 2\\
$\widehat\Theta^8$ & $(2,2)$ & 4 & 256 & 8\\\bottomrule
\end{tabular}
\end{table}

\subsection{One-loop partition function and modular invariance}

Let $\tau:=\tau_1+\I\tau_2$ be the modulus of the worldsheet torus, $\mathsf q:=e(\tau)$, $\bar{\mathsf q}:=e(-\bar\tau)$, and
label the spatial twist and temporal insertion by $a,b\in\Z{16}$. 
The gauge-lattice and right-moving fermion sums are
\begin{subequations}\begin{align}
 \vartheta_V^{a,b}(\tau)
   &=\sum_{P\in \E8\oplus \E8} e\bigl(b(P+\tfrac12 aV)\cdot V\bigr) \mathsf q^{(P+a V)^2/2}\,,\\
 \vartheta_{\mathrm{GSO}}^{a,b}(\tau)
   &=\sum_{\mu=V,S}\varepsilon_\mu \sum_{r\in D_4+\lambda_\mu}
         e\bigl(b(r+\tfrac12 a\mathbf v_R)\cdot\mathbf v_R\bigr)
         \mathsf q^{(r+a\mathbf v_R)^2/2}\,,
\end{align}\end{subequations}
with $\lambda_V=(1,0,0,0)$, $\lambda_S=\frac12(1,1,1,1)$ and
$(\varepsilon_V,\varepsilon_S)=(1,-1)$. Each complex internal boson
contributes the twisted oscillator block
\begin{equation}
\label{eq:bosonblock}
 \mathcal B(x,y;\tau) := \mathsf q^{-1/12+x(1-x)/2}
    \prod_{n=0}^{\infty} \big[(1-e(y)\mathsf q^{n+x})(1-e(-y)\mathsf q^{n+1-x})\big]^{-1}\,,
\end{equation}
where the first $n=0$ factor is omitted for $x=0$, so that
$\mathcal B(0,0;\tau)=\eta(\tau)^{-2}$. For $(a,b)\neq(0,0)$ let
$\nu:=\gcd(a,b,16)$ and attach to each coset $\gamma\in I_{\nu}^*/I_{\nu}$ the lattice
theta function
$\vartheta_{I_{\nu}+\gamma}:=\sum_{p\in I_{\nu}+\gamma}\mathsf q^{p_L^2/2}\bar{\mathsf q}^{p_R^2/2}$.
Defining $(x_{\chi i},y_{\chi i}):=(\{av_{\chi,i}\},\{bv_{\chi,i}\})$, we have
\begin{subequations}\begin{align}
 \mathcal X_{a,b}
 &=\left(\sum_{\gamma\in I_{\nu}^*/I_{\nu}} c_\gamma(a,b)\vartheta_{I_{\nu}+\gamma}\right)
   \prod_{i=1}^3\mathcal B(x_{Li},y_{Li};\tau)
   \prod_{i=1}^3\overline{\mathcal B(x_{Ri},y_{Ri};\tau)}\,,\label{eq:Xab}\\
 \mathcal X_{0,0}
 &=|\eta|^{-12}\!\sum_{p\in\Lambda}\mathsf q^{p_L^2/2}\bar{\mathsf q}^{p_R^2/2}\,,\label{eq:X00}\\
 Z_{\mathrm{orb}}
 &=\frac{1}{16\,\tau_2|\eta|^4} \sum_{a,b=0}^{15} \mathcal X_{a,b}\,
     \frac{\vartheta_V^{a,b}}{\eta^{16}}\,
     \overline{\left(\frac{\vartheta_{\mathrm{GSO}}^{a,b}}{\eta^4}\right)}\,.
\label{eq:partition}
\end{align}\end{subequations}
Each untwisted seed $(0,\nu)$ has $c_\gamma(0,\nu)=\delta_{\gamma,0}$, and
under $\SL{2,\ZZ}$ the four coefficients $c_\gamma(a,b)$ transform as
a vector through the finite Fourier transform of the fixed lattice.
The gluing is visible here. For $4\mid a$, an insertion with
$4\nmid b$ rotates the rational right-moving plane and reduces the
fixed lattice in the trace from signature $(2,2)$ to $(2,0)$. For
$4\mid a,b$ the index-two extension of $L_+\perp L_-$ reduces its
discriminant group from order sixteen to order four.

\Cref{app:modular} gives the recurrence that fixes
$c_\gamma(a,b)$ on all four $\SL{2,\ZZ}$ orbits from the seeds
$(0,1),(0,2),(0,4),(0,8)$. All $255$ nontrivial $\mathsf S$ and $255$
nontrivial $\mathsf T$ transformations close, including the reduction of
sector labels modulo sixteen, and the $(0,0)$ block is invariant by
unimodularity of $\Lambda$. Together with the order-sixteen lattice
and spin lifts, this establishes modular invariance of the cyclic
orbifold \cite{Freed:1987qk,Aoki:2004sm}. The spin-summed vacuum amplitude vanishes by
supersymmetry. Keeping the Ramond sector separate extracts the
projected chiral spectrum.

\section{Gauge shifts and the four-dimensional spectrum}
\label{sec:massless}

\subsection{Choosing the gauge embedding}
\label{sec:scan}

We keep the generator~\eqref{eq:c053g} and its lift fixed. Modulo
lattice translations and Weyl reflections, each $\E8$ has $902$ shifts
of order dividing sixteen. This is the coefficient of $X^{16}$
in the product $\prod_m(1-X^m)^{-1}$, with one factor for each of
the nine affine marks $m=1,2,2,3,3,4,4,5,6$~\cite{Choi:2003pqa}.
Writing $W_i=16V_i$, the $a=1$ condition in \Cref{eq:lm} becomes
\begin{equation}
\label{eq:shift-test}
 W_1^2+W_2^2 = 26\bmod{32}\,.
\end{equation}
Changing the sum by $32n$ changes the left-hand side of
\Cref{eq:lm} by $N_a a^2n/16\in\ZZ$ and the reduction phase
in \Cref{app:modular} by an integer. Thus, all $50\,776$
ordered pairs satisfying \Cref{eq:shift-test} use the same
coefficients $c_\gamma(a,b)$. If $m_r$ counts representatives with
$W_i^2=r\bmod32$, this number is $\sum_r m_r m_{26-r}$.

We require color and weak isospin to be simple factors of the first
$\E8$. This leaves $125$ first shifts and $6997$ ordered pairs. We
allow additional simple factors, but exclude diagonal embeddings,
subsequent breaking of unified groups and translations on $\Lambda$.

For each choice of simple factors we demand three net chiral families
of quarks and leptons, weighted by spectator multiplicities, together with a
vanishing net index for every other complex SM representation, so
that the quark-doublet index fixes the orientation of color. In terms of their $G_{\rm SM}$ gauge representations, a family of quarks and leptons (excluding right-handed neutrinos) is 
\begin{equation}
\label{eq:SMreps}
   q \,\oplus\, \bar{u} \,\oplus\, \bar{d} \,\oplus\, \ell \,\oplus\, \bar{e} \sim
    (\rep{3},\rep{2})_{\nicefrac16}\oplus(\crep{3},\rep{1})_{-\nicefrac23}\oplus
    (\crep{3},\rep{1})_{\nicefrac13}\oplus(\rep{1},\rep{2})_{-\nicefrac12}\oplus(\rep{1},\rep{1})_{1}\,, 
\end{equation}
where hypercharges are given as subscripts. We denote by $d\sim(\rep{3},\rep{1})_{-\nicefrac13}$ a chiral superfield in the conjugate representation of $\bar d$. All fields $d_i$ in \Cref{tab:c053-spectra} are exotics, which must pair up with the extra $\bar d$'s and decouple.
We then solve for the hypercharge generator $t_Y$
orthogonal to every unbroken root with $\Tr Y=0$ (so that $\U1_Y$ is anomaly free, see \Cref{sec:anomalies}) and $2t_Y^2=\nicefrac53$.
For example, the multiset of $6Y$ on $(\rep{3},\rep{2})$ must
equal the multiset of $-6Y$ on $(\crep{3},\rep{2})$
augmented by three entries equal to one. After canceling identical
linear forms, we match an unpaired entry in turn to each possible
partner. Each match imposes a new linear equation. We apply the same
procedure to the other representations, discarding any solution
space with minimum $t_Y^2>\nicefrac56$. The norm constraint leaves only
isolated solutions.

We count a component as fractionally charged if
\begin{equation}\label{eq:frac}
 Y+w/2+z_C/3\notin\ZZ \,,
\end{equation}
where $w$ is twice the weak isospin modulo two and $z_C$ is color
triality, $+1$ for a triplet. This excludes ordinary quark charges.
Let $N_{\rm frac}^{(j)}$ count such components in sectors $a=j\bmod4$ and
$N_{\rm frac}=\sum_jN_{\rm frac}^{(j)}$. \Cref{tab:search} shows how the
minima change when hypercharge can involve the second $\E8$.

\begin{table}[t!]
\centering\small
\caption{Three-generation spectra. Each choice of simple factors
and hypercharge counts separately. The second row includes the
first. Different embeddings can realize the two minima.}\label{tab:search}
\begin{tabular}{lrrrr}\toprule
Hypercharge & Shift pairs & Embeddings & $\min N_{\rm frac}$ &
$\min |N_{\rm frac}^{(1)}-N_{\rm frac}^{(3)}|$\\\midrule
First $\E8$ only &80&87&72&32\\
Both $\E8$ factors allowed &96&121&64&24\\\bottomrule
\end{tabular}
\end{table}

The two spectra with $N_{\rm frac}=64$ each contain $40$ fractional
components that are neutral under the non-Abelian part of the second $\E8$.
Asking instead which spectra avoid such hidden-singlet exotics altogether
narrows the sample to eleven embeddings.
In each case, we find a lattice vector relating electric charge to
color and hidden center charges, as illustrated for Model~1 in
\Cref{sec:centers}. Requiring every hidden simple factor acting
on fractional matter to be asymptotically free at the orbifold point
leaves the three embeddings in \Cref{tab:comparison}.

\begin{table}[t!]
\centering\small
\caption{The three surviving embeddings. The one-loop convention is
$16\pi^2\,\dd g/\dd \ln\mu=bg^3$, and $b_{\rm hid}$ refers to the two hidden $\SU4$ factors.}
\label{tab:comparison}
\begin{tabular}{lrrrrr}\toprule
Model & Components &$N_{\rm frac}$&$b_3$&$b_L$&$b_{\rm hid}$\\\midrule
Model~1 &296&72&3&11&$(-3,-4)$\\
Model~2 &296&72&3&11&$(-3,-4)$\\
Model~3 &312&80&9& 5&$(-3,-3)$\\\bottomrule
\end{tabular}
\end{table}

The gauge embedding for Model~1 is given in \Cref{eq:shifts}. The other two models include the shifts (recalling that $W_i=16 V_i$) with $W_2=\tfrac12(-1,1,1,1,5,5,5,27)$ and
\begin{equation}
\begin{array}{c|cc}
 & W_1 & 6t_Y\text{ in the first }\E8\\ \hline
\text{Model 2} &(0,1,1,1,2,3,4,12)&(-3,-1,-1,-1,-3,3,0,0)\\
\text{Model 3} &(0,1,1,2,2,2,3,11)&(3,0,0,1,1,1,3,3)
\end{array}
\end{equation}
Their hidden hypercharge components vanish. Model~1 and Model~2 have
eight $Y=0$ weak doublets and no fractional color triplets.
Model~3 has no such doublets, but its fractional color triplet and
antitriplet transform under different hidden \SU4
factors. We return to the consequences for running couplings below.

\subsection{Gauge group and massless matter}

\begin{figure}[b!]
\centering
\begin{tikzpicture}[
 >=Stealth,
 src/.style={draw=black!75, rounded corners=3pt, align=center,
             inner sep=5pt, font=\small, fill=gray!8, minimum width=3.7cm},
 dst/.style={draw=black!75, rounded corners=3pt, align=center,
             inner sep=5pt, font=\small, fill=blue!6, minimum width=8.6cm},
 dead/.style={draw=black!50, dashed, rounded corners=3pt, align=center,
              inner sep=5pt, font=\small, fill=orange!6, minimum width=8.6cm}
]
 \node[src] (e81) at (0, 2.25) {$\E8^{(1)}$\\{\footnotesize rank $8$}};
 \node[src] (e82) at (0, 0.75) {$\E8^{(2)}$\\{\footnotesize rank $8$}};
 \node[src] (lp)  at (0,-0.75) {$L_+\subset \mathds T^6_L$\\{\footnotesize rank $2$, $v_L=0$}};
 \node[src] (kl)  at (0,-2.25) {$K_L\subset \mathds T^6_L$\\{\footnotesize rank $4$, $v_L=\frac{1}{16}(1,5)$}};
 \node[dst]  (g1) at (7.8, 2.25) {$\SU3_C\times\SU2_L\times\U1_Y\times\SU2'\times\U1^3$ \ {\footnotesize(rank $8$)}};
 \node[dst]  (g2) at (7.8, 0.75) {$\SU4_1\times\SU4_2\times\U1^2$ \ {\footnotesize(rank $8$)}};
 \node[dst, fill=teal!6] (g3) at (7.8,-0.75) {$\SU2_+\times\SU2'_+$ \ {\footnotesize(rank $2$, enhanced from $A_1^2$)}};
 \node[dead] (g4) at (7.8,-2.25) {\textbf{Projected out} \ {\footnotesize($-4$ Cartan currents $\Rightarrow$ rank $22\to 18$)}};
 \draw[thick, ->] (e81.east) -- (g1.west) node[midway, above, font=\scriptsize] {$V_1$};
 \draw[thick, ->] (e82.east) -- (g2.west) node[midway, above, font=\scriptsize] {$V_2$};
 \draw[thick, ->] (lp.east)  -- (g3.west) node[midway, above, font=\scriptsize] {fixed};
 \draw[thick, dashed, ->] (kl.east) -- (g4.west) node[midway, above, font=\scriptsize] {twisted};
\end{tikzpicture}
\caption{Origin of the rank-$18$ gauge group~\eqref{eq:G4D}. The five
extra Abelian factors are $\U1_{\rm anom}\times\U1^4$, with
$\U1_{\rm anom}$ anomalous. \Cref{tab:c053-spectra} lists all
their charges.}
\label{fig:rank-reduction}
\end{figure}
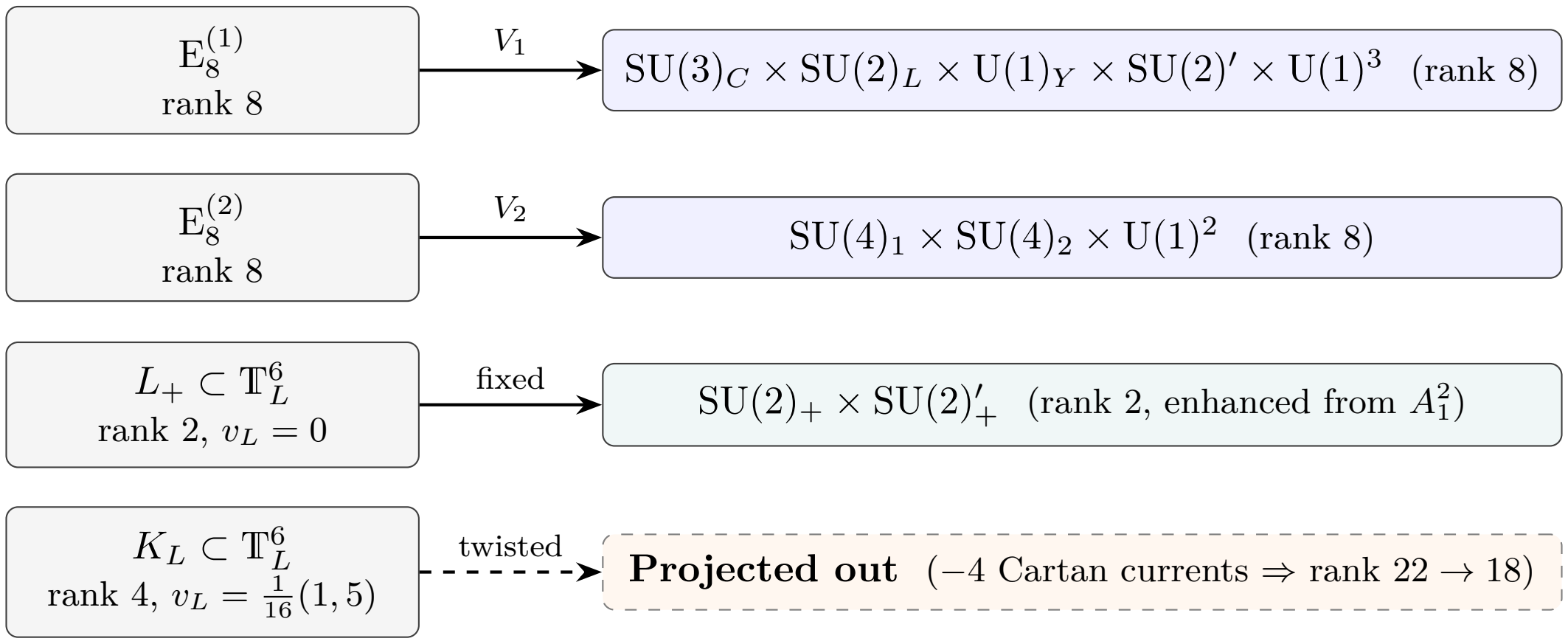

Gauge bosons come from the $\E8\times\E8$ roots with
$\alpha\cdot V\in\ZZ$, the Cartan currents, and the roots of $L_+$. A
twisted-sector vector would need the right-moving excitation
$\psi^\mu_{-1/2}$, which already costs $\nicefrac12$, on top of
$\delta_R(a)>0$. All gauge bosons are therefore untwisted. The $56$
vector multiplets generate, up to central identifications,
\begin{equation}
\label{eq:G4D}
   G_{\mathrm{4D}}= G_{\rm SM} \x\SU2'\x\SU4_1\x\SU4_2\x\SU2_+\x\SU2'_+\x\U1^5
\end{equation}
with $G_{\rm SM}=\SU3_C\x\SU2_L\x\U1_Y$.
The subscripts on the hidden groups distinguish the two factors.
All simple algebras have level one. The two invariant left-moving
directions enhance to $\SU2_+\x\SU2'_+$,
whereas the four Cartan currents of the rotated block are projected
out. This leaves rank $18$ (cf.~\Cref{fig:rank-reduction}).
In an orthonormal basis $e_i$ of the first $\E8$ we take the ordered
color roots $e_3-e_4,e_4-e_5$, the weak root $e_1+e_2$ and the
flavor root $e_1-e_2$ of $\SU2'$, which acts as a gauged flavor symmetry. The hypercharge of a state with shifted
gauge momentum $P_{\rm sh}$ is $Y=t_Y\cdot P_{\rm sh}$ with
\begin{equation}
\label{eq:hypercharge}
t_Y=\tfrac16(0,0,1,1,1,-3,-3,-3\,;\,0^8)\,,\qquad
 k_Y=2t_Y^2=\nicefrac53\,,\qquad 
 t_Y\cdot V=-\nicefrac12 \,.
\end{equation}

In the sector $T_a$, let $P_{\mathrm{sh}}:=P+aV$, $r_{\mathrm{sh}}:=r+a\mathbf v_R$
and let $(p_L,p_R)$ be the internal momentum. The mass equations are
\begin{equation}\label{eq:massformula}
 \frac{\alpha'M^2}{4} = \frac12 P_{\mathrm{sh}}^2+\frac12p_L^2+N_L+\delta_L(a)-1
 = \frac12 r_{\mathrm{sh}}^2+\frac12p_R^2+N_R+\delta_R(a)-\frac12 \,.
\end{equation}
For massless left-chiral matter the right-moving Ramond ground state
saturates the right-hand side, and the left-moving budget fixes the
allowed gauge and $L_+$ weights and $N_L$. A candidate state with
insertion phase
$\varphi := P\cdot V-r\cdot\mathbf v_R+\tfrac12 a\Delta+\varphi_{\mathrm{osc}}$
has multiplicity $\frac1{16}\sum_b c_\gamma(a,b)\,e(b\varphi)$, weighted
by oscillator and lattice degeneracies, where a term contributes only
if the internal momentum lies in $I_{\nu}^*$. Exact evaluation in
$\QQ(e(1/32))$ gives a nonnegative integer for every candidate.

Excluding the universal axio-dilaton $S$, we find $100$ chiral
supermultiplets with $296$ complex components, distributed over the
sectors as in \Cref{tab:sector_counts}. Grouping states with
identical sectors and gauge quantum numbers gives $91$ types.
\Cref{tab:c053-spectra} resolves four of these into two insertion
eigenstates each, giving $95$ records $M_i$. The resulting three net
SM families and their vector-like triplet and doublet pairs are
summarized in \Cref{tab:SM}.

\begin{table}[t!]
\centering\small
\caption{Left-chiral matter of Model~1, excluding $S$. Unlisted sectors
do not contribute at this helicity.}\label{tab:sector_counts}
\begin{tabular}{lrrrrrrrrrrr}\toprule
Sector &$U$&$T_1$&$T_2$&$T_4$&$T_6$&$T_8$&$T_9$&$T_{11}$&$T_{12}$&$T_{13}$&Total\\\midrule
Gauge types &17&6&20&7&13&12&1&1&7&7&91\\
Records &17&6&22&8&13&12&1&1&8&7&95\\
Supermultiplets &17&6&22&8&13&16&1&1&8&8&100\\
Complex components &77&24&53&16&29&33&8&4&16&36&296\\
\bottomrule
\end{tabular}
\end{table}

\begin{table}[t!]
\centering\small
\caption{Three net families. Indices are weighted by the dimensions
under the additional gauge factors and resolved by the order of the
twist. The order-sixteen (odd) sectors contribute no net
Standard-Model index. All other complex Standard-Model representations
have zero net index.}
\label{tab:SM}
\begin{tabular}{lccrrrrr}
\toprule
Field & $(\SU3_C,\SU2_L)_Y$ & $(n,\bar n)$&
 $U$& Order 8 & Order 4 & Order 2 & Net\\\midrule
$q$      & $(\rep{3},\rep{2})_{\nicefrac16}$  &$(3,0)$&2&1&0&0&3\\
$\bar u$ & $(\crep{3},\rep{1})_{-\nicefrac23}$&$(3,0)$&2&1&0&0&3\\
$\bar d$ & $(\crep{3},\rep{1})_{\nicefrac13}$ &$(9,6)$&1&3&1&$-2$&3\\
$\ell$   & $(\rep{1},\rep{2})_{-\nicefrac12}$ &$(10,7)$&1&3&$-1$&0&3\\
$\bar e$ & $(\rep{1},\rep{1})_1$              &$(3,0)$&2&1&0&0&3\\
\bottomrule
\end{tabular}
\end{table}

The seven $Y=+\nicefrac12$ doublets $\bar\ell_i$ and ten $Y=-\nicefrac12$ doublets
$\ell_i$ contain the Higgs candidates. Which combinations are leptons
and which are Higgs fields is decided only after vector-like pairs
receive masses along a vacuum branch, so the analysis below keeps all
doublets and all nine $\bar d$-type and six $d$-type triplets.

\subsection{Anomalies and Green--Schwarz cancellation}\label{sec:anomalies}

The cubic anomalies of color and both hidden $\SU4$ factors
vanish. The four $\SU2$ factors, ordered as $L$, flavor,
$+$ and $+'$, have $34,34,8,8$ doublets, respectively, so none has a
Witten anomaly. We use the following basis of the commuting Cartan
subspace, with $f_i$ the orthonormal coordinates of the second $\E8$,
\begin{equation}
\label{eq:U1basis}
  (t_1,\ldots,t_6)=(e_3+e_4+e_5,e_6,e_7,e_8, f_1-f_2-f_3-f_4,f_5+f_6+f_7-f_8)\,.
\end{equation}
For $Q_i=t_i\cdot P_{\rm sh}$ and $\mathbf Q=(Q_1,\ldots,Q_6)$, the norms of the mutually orthogonal $t_i$
and the traces of the charges are
\begin{equation}
 (t_1^2,\ldots,t_6^2)=(3,1,1,1,4,4)\,,\qquad
 \Tr\mathbf Q=(-9,-6,-9,12,30,54)\,.
\end{equation}
Summing over the spectrum yields
\begin{equation}
\label{eq:anoms}
  \Tr(Q_i\,T_{\mathfrak g})=\frac{\Tr Q_i}{24}\quad\text{and}\quad
  \Tr(Q_iQ_jQ_k)=\frac{(t_j\cdot t_k)\Tr Q_i+(t_i\cdot t_k)\Tr Q_j+(t_i\cdot t_j)\Tr Q_k}{12}
\end{equation}
for every simple gauge factor $\mathfrak g$, with the Dynkin index $T(\rep{n})=\nicefrac12$
for fundamentals and $T(\rep{6})=1$ for the antisymmetric tensor
of $\SU4$. There is a single anomalous direction. We choose its generator
\begin{equation}
\label{eq:tA}
 t_{\rm anom} = \tfrac23\sum_{i}\frac{\Tr Q_i}{t_i^2}\,t_i
     = (0,0,-2,-2,-2,-4,-6,8\,;\,5,-5,-5,-5,9,9,9,-9)\,,
\end{equation}
which satisfies
\begin{equation}
  k_{\rm anom}:=2t_{\rm anom}^2 = 1104\,,\qquad 
  \Tr Q_{\rm anom} = 828\,,\qquad
  t_{\rm anom}\cdot t_Y = \Tr Y=0\,.
\end{equation}
Here, $k_{\rm anom}$ is the level of the $\U1_{\rm anom}$ current, normalized as
$k_Y$ in \Cref{eq:hypercharge}. In this normalization $\Tr(Q_{\rm anom} Y^2)=\nicefrac{115}{2}$, 
and the mixed anomalies are universal~\cite{Casas:1987us,Kobayashi:1996pb}, i.e.
\begin{equation}
 \Tr(Q_{\rm anom} T_{\mathfrak g})=\frac{\Tr(Q_{\rm anom}Y^2)}{k_Y}=\frac{\Tr Q_{\rm anom}^3}{3k_{\rm anom}}
 =\frac{\Tr Q_{\rm anom}}{24}=\frac{69}{2}\,.
\end{equation}
All terms in the anomaly
polynomial contain the anomalous field strength and are canceled by the
universal Green--Schwarz axion. This axion gives a St\"uckelberg mass
only to $\U1_{\rm anom}$~\cite{Dine:1987xc,Kobayashi:1996pb}. Since $\Tr Y=0$ by construction, $\U1_Y$ remains massless and anomaly free.

\subsection{Fractional charges and the hidden gauge groups}
\label{sec:centers}

All $72$ fractional components are color singlets. There are fourteen
hidden quartets with $Y=\pm\nicefrac12$ and two weak doublets of hidden
quartets with $Y=0$. Every component has electric charge $\pm\nicefrac12$.
The remainder of the hidden matter consists of a neutral
bifundamental and two antisymmetric tensors for each hidden factor.
In particular, a fundamental of one group can have integer charge
if it is also a fundamental of the other.

There is a simple reason for this pattern. Choose the following
ordered simple roots of the two hidden groups,
\begin{equation}
 \alpha^{(1)}=(f_7+f_8,\ f_6-f_7,\ f_5-f_6)\,,\qquad
 \alpha^{(2)}=(f_2-f_3,\ f_3-f_4,\ f_1+f_4)\,.
\end{equation}
Write $z_i$ for the parity of the number of boxes of a representation
of $\SU4_i$, so that $-\Id_4$ acts as $(-1)^{z_i}$.
For a weight $P_{\rm sh}$ the two parities are obtained by pairing
with $\alpha^{(1)}_1+\alpha^{(1)}_3$ and $\alpha^{(2)}_1+\alpha^{(2)}_3$ modulo two.
With $\alpha^{(C)}=(e_3-e_4,e_4-e_5)$ and $\rho=e_1+e_2$, let us introduce
\begin{align}
 \xi&:=t_Y+\frac{\alpha^{(C)}_1-\alpha^{(C)}_2}{3}+\frac{\rho}{2}
      +\frac{\alpha^{(1)}_1+\alpha^{(1)}_3+\alpha^{(2)}_1+\alpha^{(2)}_3}{2}  \nonumber\\
 &=\tfrac12(1,1,1,-1,1,-1,-1,-1\,;\,1,1,-1,1,1,-1,1,1)\,.
\end{align}
Both halves belong to the corresponding $\E8$ lattice and
$\xi\cdot V=0$. Self-duality therefore gives
$\xi\cdot(P+aV)\in\ZZ$ in every sector. Since $T^3_L=w/2\bmod1$,
\begin{equation}
\label{eq:center}
  Q_{\rm em}+\frac{z_C}{3}+\frac{z_1+z_2}{2}=0\bmod1 \,.
\end{equation}
This relation holds for massive states as well. It is additive under
tensor products and proves that every simultaneous singlet of color
and both hidden groups has integer electric charge. In particular,
it applies to composites involving the bifundamental.

For the other embeddings we test the same construction by replacing
the hidden term in $\xi$ by $\tfrac12\sum_i n_i\alpha_i^{\rm hid}$,
where $n_i=0,1$ and $\alpha_i^{\rm hid}$ are all hidden simple roots.
Requiring integral pairing with these roots together with
$\xi\in \E8\oplus \E8$ and $\xi\cdot V\in\ZZ$ succeeds for eleven embeddings,
whereas in the remaining $110$ the presence of a massless fractional hidden
singlet obstructs any such vector.

Including spectator multiplicities, the first hidden group sees
$7(\rep{4}+\crep{4})+2\,\rep{6}$ and the second sees
$6(\rep{4}+\crep{4})+2\,\rep{6}$. The bifundamental
contributes four fundamentals to each count in our convention.
For $16\pi^2\,\dd g_i/\dd\ln\mu=b_i^{\rm gauge}g_i^3$ at one loop,
\begin{equation}
 b_1^{\rm gauge}=-12+7+2=-3\,,\qquad
 b_2^{\rm gauge}=-12+6+2=-4\,.
\end{equation}
If the two groups confine, \Cref{eq:center} gives precisely the
charge quantization needed for a crypton scenario
\cite{Benakli:1998ut}. The dynamics is more involved. In addition
to the bifundamental $M_6$ linking the groups, there is an untwisted
coupling $M_5M_7M_8$ of a non-Abelian singlet to the two antisymmetric tensors
of the first group. The three gauge roots can sum to zero and the
fields come from three different planes, so the coupling is nonzero.
On the FI directions in \Cref{eq:branch,eq:secondbranch},
$M_5$ has zero VEV. The bifundamental has no conjugate partner.
For the four tensors $M_7,M_8,M_{52},M_{85}$ the charge equations
leave only the bare bilinear $M_{52}M_{85}$, which has $\sum H_2=0$
(with $H_i$ the right-moving $H$-charge in plane $i$, see \Cref{sec:ut-yuk})
and is absent by the second-plane rule of \Cref{sec:fi}.

Even after all candidate fractional masses on these directions are
included, the two groups still see at least six and five fundamental
pairs, respectively, in the above counting. For comparison, the
$s$-confining $\SU4$ theory with two antisymmetric tensors
has three pairs and no tree-level superpotential
\cite{Csaki:1996zb}. The infrared phase depends on the matter
representations and their interactions~\cite{Seiberg:1994pq,Intriligator:1995ax}.
The one-loop coefficients establish asymptotic freedom. Whether the
coupled theory confines or flows to an interacting fixed point remains open.
\Cref{sec:hidden} considers a direction on which the two
groups break to a single symplectic group.

\subsection{Untwisted Yukawa couplings and gauged flavor}\label{sec:ut-yuk}

The three quark doublets $(M_{16},M_{17},M_{45})$ are singlets of
$\SU2'$. The two untwisted up antiquarks form the flavor
doublet $M_2$, while $M_{24}$ is a singlet in $T_2$. The positive
hypercharge doublet $M_{13}$ is also a flavor doublet. The untwisted
superpotential contains
\begin{equation}\label{eq:upcubic}
 W\supset y\,M_{16}\epsilon_{AB} M_2^A M_{13}^B \,.
\end{equation}
For example, the first-$\E8$ momenta in this order can be chosen as
\begin{equation}
 \tfrac12(-1,-1,-1,-1,1,-1,-1,1)\,,\quad
 \tfrac12(-1,1,1,1,-1,1,1,1)\,,\quad 
 (1,0,0,0,0,0,0,-1)\,.
\end{equation}
They sum to zero and the scalar $H$-charges occupy the first, third
and second planes, respectively, where $H_i$ denotes the charge of the bosonized right-moving fermion in plane $i$. Both the root structure constant
and the free-fermion correlator are nonzero. The same argument gives
the down-type and charged-lepton couplings $M_{17}M_3M_{12}$ and
$M_{10}M_{11}M_{12}$, with flavor indices contracted by $\epsilon$.
There are also nonzero untwisted invariants
$M_1(M_2 M_3)$ and $M_{14}M_{16}M_{17}$, where the first uses the
flavor antisymmetric tensor and both use the color antisymmetric
tensor. They couple antiquarks or quark doublets to color triplets.

All three models in \Cref{tab:comparison} contain the untwisted baryon-number-violating coupling $\bar u\bar d\bar d$, in Model~1 the term $M_1(M_2M_3)$. Its effect depends on the projection onto light fields, which we discuss in \Cref{sec:proton}.

\section{Vacua, exotic masses and quark flavor}
\label{sec:vacua}

The FI term forces some fields to acquire VEVs, but leaves a
choice of which fields do so. We compare three such choices,
the sets $I$, $I'$ and $I''$ of fields with nonzero VEVs given in
\Cref{eq:branch,eq:secondbranch,eq:hiddenbranch}, respectively.
\Cref{tab:branches} shows how
much this choice matters. On $I$ the untwisted Higgs candidates
remain light. On $I'$ they become massive, and two more pairs of
color triplets decouple. On $I''$ the hidden groups also break,
opening mass terms for both fractionally charged weak doublets.

We count massive pairs of down-type triplets and ordinary $|Y|=\nicefrac12$
doublets by $r_d$ and $r_L$, respectively. The number $r_m$ counts
massive $Y=0$ doublet multiplets, each a quartet under the hidden
group. In the supersymmetric theory below the induced masses and
above any strong-coupling scale, the one-loop coefficients are
$b_3=3-r_d$ and $b_L=11-r_L-2r_m$.

\begin{table}[htbp]
\centering\small
\caption{Three FI directions in Model 1. Ranks refer to generic VEVs with
the alignments specified below. Inequalities on $N_{\rm frac}$ count
light complex components. The ranges allow for undetermined
higher-point amplitudes. On all three directions $\rank Y_u\leq2$.}
\label{tab:branches}
\begin{tabular}{lccccccc}\toprule
Direction & Hidden group & $r_d$ & $b_3$ & $r_L$ & $r_m$ & $b_L$ & $N_{\rm frac}$\\\midrule
$I$ & $\SU4^2$ & 2 & $+1$ & 2 & 0 & 9 & $\geq56$\\
$I'$ & $\SU4^2$ & 4 & $-1$ & $4,5$ & 0 & $7,6$ & $\geq64$\\
$I''$ & $\mathrm{USp}(4)$ & 4 & $-1$ & 3 & $0,1,2$ & $8,6,4$ & $\geq16$\\\bottomrule
\end{tabular}
\end{table}

\subsection{Canceling the FI term}
\label{sec:fi}

We first cancel the FI term of $\U1_{\rm anom}$ by giving VEVs to chiral
fields neutral under $G_{\rm SM}$, both hidden groups and
$\SU2_+\times\SU2'_+$. There are $27$ such
multiplet types ($43$ components), some of them $\SU2'$
doublets, and all in even sectors. With
$\mathbf Q(M):=(Q_1,\ldots,Q_6)(M)$ and $\zeta_i:=|\VEV{M_i}|^2/\lambda_{\rm FI}$,
where the FI term of $Q_j$ is $\lambda_{\rm FI}\Tr Q_j$ with a common one-loop coefficient $\lambda_{\rm FI} := g^2 M_{\rm P}^2/192\pi^2 >0$~\cite{Dine:1987xc,Atick:1987gy}, where $g$ is the universal four-dimensional gauge coupling at the string scale, $g^{-2}=\operatorname{Re}\VEV{S}$, and $M_{\rm P}$ is the reduced Planck mass, the leading Abelian
$D$-flatness conditions for a set $I$ of fields with nonzero VEVs, or
\emph{support}, read
\begin{equation}
\label{eq:FI}
  \sum_{~i\in I~}\mathbf Q(M_i)\,\zeta_i = -\Tr\mathbf Q
  \qquad\text{with}\qquad
  \qquad \zeta_i>0\,,
\end{equation}
where $|\VEV{M_i}|^2$ adds up the squared moduli of all components
of all copies of $M_i$, which share the same Abelian charges, in a canonically normalized basis. Each $\SU2'$ doublet copy
contributes a $D$-term vector of length proportional to its squared norm and
free orientation, so the $\SU2'$ $D$-terms can be canceled
whenever no single vector exceeds half the total length.

The worldsheet quantum symmetry $\ZZ_{16}^Q$, acting on $T_a$ by
$e(a/16)$, already obstructs exotic decoupling. Its fourth power acts
by $e(a/4)$ and is unbroken if VEVs occur only in sectors with
$4\mid a$. A supersymmetric mass then pairs conjugate representations
with opposite $\ZZ_4^Q$ charges, so an excess of charge-$1$ over
charge-$3$ components stays massless. \Cref{tab:quantum} shows
that at least $64$ components survive. To evade this bound one must
activate a field in $T_2$ or $T_6$. All supports considered here
preserve at least $\ZZ_2^Q$.

\begin{table}[t!]
\centering\small
\caption{Fractional components in Model~1. The last column assumes unbroken
$\ZZ_4^Q$.}\label{tab:quantum}
\begin{tabular}{lrrr}\toprule
Representation & $N_{\rm frac}^{(1)}$ & $N_{\rm frac}^{(3)}$ & Massless at least\\\midrule
Weak singlets, $|Y|=1/2$ &52&4&48\\
Weak doublets, $Y=0$ &16&0&16\\\midrule
Total &68&4&64\\\bottomrule
\end{tabular}
\end{table}

We test perturbative $F$-flatness by excluding every pure VEV
monomial and every source linear in another field in the massless
superpotential. A term with fields $X_j$ and VEV insertions
$\prod_{i\in I}M_i^{n_i}$ must satisfy Abelian gauge invariance,
$\ZZ_{16}^Q$ conservation and $\SU2'$ center invariance,
\begin{align}
  \sum_i n_i\mathbf{Q}(M_i)&=-\sum_j\mathbf{Q}(X_j)\,,\nonumber\\
  \sum_i n_i a(M_i)+\sum_j a(X_j)&= 0\bmod{16}\,,\qquad
  \sum_i n_i\epsilon(M_i)+\sum_j\epsilon(X_j) = 0\bmod2\,,
\label{eq:monomials}
\end{align}
with $n_i\in\ZZ_{\ge0}$, $a(M)$ the twisted sector of $M$, and $\epsilon=1$ ($0$) for a flavor doublet
(singlet). A sphere amplitude with $m$ fields, including two Ramond vertices, 
needs $m-3$ picture changes. Each chiral scalar has $\sum_i H_i=1$. 
Since each picture change absorbs at most one unit
in one plane, the total in every plane must be a positive integer.
If every sector is a multiple of four, the second plane is untwisted
and the external states have no right-moving momentum or oscillator
there. Derivatives of the same complex chirality cannot contract
with each other, so $\sum H_2=1$ exactly~\cite{Choi:2007nb,Kobayashi:2011cw}. 
We call this the second-plane rule.

We count each support once. For
independent charges (nullity zero) the first equation fixes the exponents. With
one relation (nullity one) the exponents lie on an integral line. On an unbounded
ray, sixteen primitive steps preserve both congruences. The $H$ sums
are nondecreasing, so two periods suffice to test positivity. The
current test below is needed only at $\sum H_2=1$. Further steps
either increase this sum or add only fields of zero current charge.

Of the $382$ supports in \Cref{tab:flat} with no perturbative
$F$-term source, $40$ have independent charges and $342$ have one
relation. An allowed monomial need not have a nonzero coefficient.
We therefore bound a mass matrix's rank by the maximum number of
candidate entries with no shared row or column, treating each copy
independently. Correlated coefficients can reduce the actual rank.
The last column shows how often this test permits $56$ fractional
components to remain. No support in the table permits fewer.

\begin{table}[t!]
\centering\small
\caption{VEV supports in Model~1, grouping copies with the same gauge
quantum numbers within each sector. We count each support once.
The fourth column counts supports with no allowed perturbative source.
The last counts those for which the fractional mass bound is $56$.}
\label{tab:flat}
\begin{tabular}{lcrrr}\toprule
Charge nullity & $\ZZ_4^Q$ & $D$-flat & Source-free & Bound of $56$\\\midrule
0 & preserved &25&18&0\\
0 & broken &275&22&4\\
1 & preserved &300&161&0\\
1 & broken &5639&181&33\\\bottomrule
\end{tabular}
\end{table}

For Model~2 the same test gives $31+211$ supports, of which only
three, all with one charge relation, allow $56$ fractional components.
For Model~3 we find $5+15$ supports. Its $24$ fractional colored
components cannot pair while the two hidden groups remain unbroken.
At most five of its eight ordinary down-type pairs can acquire
masses on these supports. Thus $b_3\geq9-5=4$. The weak-doublet
mass matrix can have rank at most four, giving $b_L\geq5-4=1$.
Whether either bound is saturated requires the corresponding correlators.

\subsection{Triplet and doublet masses with unbroken hidden groups}
\label{sec:branch-masses}

To break $\Z4^Q$ while keeping the untwisted Higgs candidates
$M_{13}$ light, we choose the following solution of \Cref{eq:FI},
\begin{equation}
\label{eq:branch}
  I = (9,32,47,55,72)\,,\qquad
  \zeta = \tfrac15(36,24,12,72,132)\,.
\end{equation}
The indices refer to the fields $M_i$ in \Cref{tab:c053-spectra}. The five
fields come from $U,T_2,T_4,T_6,T_8$, respectively.
The flavor doublet $M_9$ and the two copies of $M_{72}$ can be aligned along
a single isospin axis, with $M_9$ and the first copy of $M_{72}$ parallel and
the second copy antiparallel. Assigning the two copies of $M_{72}$ squared norms
$48\lambda_{\rm FI}/5$ and $84\lambda_{\rm FI}/5$ cancels all three $\SU2'$ $D$-terms,
breaking $\SU2'$ completely and leaving $\Z2^Q$ unbroken.

Because the Abelian charges of the five fields are linearly independent, no nonconstant pure
VEV monomial is gauge neutral. Solving for a superpotential term linear in any
remaining neutral field yields a single nonnegative integral solution, the
bilinear $M_{71}M_{72}$ of fields massless at the orbifold point, which has
$\sum H_2=0$ and cannot be dressed by higher VEV insertions. Consequently, the
benchmark direction~\eqref{eq:branch} is $F$-flat to all perturbative orders in
the massless superpotential, independently of higher-point correlation functions.

For each pair of matter fields the same charges fix the
exponents of all possible VEV insertions. For the exotic masses studied
below, every solution of the selection rules has precisely one insertion.
The coefficients in the following expressions carry implicit copy indices,
and flavor doublets are contracted with $\epsilon_{AB}$.

The fractional states have two candidate mass terms,
\begin{equation}\label{eq:fracmass}
 W_{\rm frac}^{\rm cand} = \kappa_1 M_{20}M_{93}M_{32}+\kappa_2 M_{23}M_{80}M_{47}\,.
\end{equation}
Each pairs a hidden quartet with an antiquartet, leaving all eight
$Y=0$ weak doublets light. Hence $N_{\rm frac}\geq56$. If both masses
are present, the hidden one-loop coefficients just below these thresholds
are $(-4,-5)$ in the absence of other thresholds. Both couplings involve
a single left-moving oscillator on $K$, in $M_{93}$ and $M_{23}$,
respectively. Their values require excited twist-field correlators.

For the ordinary down-type triplets the candidate terms are
\begin{equation}\label{eq:dmass}
 W_d^{\rm cand} = M_3(\lambda_1 M_{15}M_9+\lambda_2 M_{78}M_{72})
                + \lambda_3 M_{25}M_{78}M_{55} + \lambda_4 M_{26}M_{66}M_{72}\,.
\end{equation}
There are two distinct worldsheet calculations. The first two terms
contain an untwisted field. The coupling $\lambda_1$ follows from a
nonzero root structure constant. For $\lambda_2$ the untwisted vertex
is the identity in the internal Narain boson theory. The internal
correlator therefore reduces to the two-point pairing of the $T_8$
ground states. The gauge momenta can sum to zero, the scalar $H$-charges
sum to $(1,1,1)$ and the pairing is nondegenerate on the two copies
of $M_{78}$ and $M_{72}$ (\Cref{app:flavor}). In particular,
writing $v_{72,l}^B$ for the two doublet VEVs, the block between
$M_3^A$ and $M_{78,k}$ is proportional to
$\epsilon_{AB}(\lambda_2)_{kl}v_{72,l}^B$. Both factors
in copy and flavor space are invertible for the alignment specified
above. This block alone has rank two.

The last two operators each contain one field from $T_2$, $T_6$
and $T_8$. A right-moving current on the rational plane is
single-valued around all three. In units fixed in
\Cref{app:flavor}, the charges $\mathcal J$ in sector order are
$(+1,+1,0)$ for $\lambda_3$ and $(-1,-1,0)$ for $\lambda_4$.
A contour surrounding the three insertions can shrink to a point
on the other side of the sphere. Its residues must sum to zero
(cf.~\Cref{eq:ward}), so $\lambda_3=\lambda_4=0$.
Only the two rows of $M_3$ remain. The mass matrix has rank $r_d=2$,
leaving seven $\bar d$ and four $d$ multiplets, or $33$ complex
components. Above the thresholds of the surviving colored matter,
\begin{equation}\label{eq:b3}
   b_3=-3+(6-r_d) = +1 \,.
\end{equation}
Thus the VEVs in \Cref{eq:branch} do not restore QCD asymptotic
freedom.

The corresponding terms for the $|Y|=\nicefrac12$ weak doublets are
\begin{equation}\label{eq:Hmatrix}
 W_L^{\rm cand} = \mu_1 M_{88}M_{11}M_{47} + \mu_2 M_{76}M_{43}M_{55}
                + \mu_3 M_{65}M_{44}M_{72} \,.
\end{equation}
The $T_{12}$ and $T_4$ ground states in $\mu_1$ have a nonzero
two-point pairing. The current forbids $\mu_3$. For $\mu_2$ the
charges cancel, which leaves a genuine three-twist calculation.

The useful quantity is the norm of the coupling to the two copies
of $M_{76}$. In a four-point function with the $T_2,T_6$ fields
and their conjugates, this norm squared is the leading coefficient
when $T_2$ approaches $T_6$. Pairing each twist with its conjugate
instead gives a sum over ordinary lattice momenta. As shown in
\Cref{app:sew}, the signs from the lattice vertices reduce
this sum to two positive contributions. Thus $\mu_2$ couples one
linear combination of the two copies. It shares neither a row nor
a column with $\mu_1$, so $r_L=2$, leaving $26$ ordinary doublet
components and $b_L=9$.

Can the same three-twist coupling change the running of QCD?
Consider a second solution,
\begin{equation}\label{eq:secondbranch}
 I'=(4,9,32,69,72)\,,\qquad 
 \zeta'=(12,16,8,20,24)\,.
\end{equation}
The charges are again independent and the source test gives no
perturbative $F$-term. We use the same alignment as before, now
splitting $\zeta'_{72}=24$ into $4+20$. The untwisted coupling
$M_1M_{14}M_4$ gives a third triplet
mass in addition to the two from $M_3$. The fourth comes from
\begin{equation}
\label{eq:central}
   W\supset M_{25}M_{66}\,\sum_{k=1}^2 C_k M_{69,k}\,.
\end{equation}
Here the two nonzero current charges are reversed relative
to $\mu_2$. The norm is again nonzero, $\|C\|^2\simeq1.35554$ for the internal bosons in unit two-point normalization. This time it is the
field with two copies that acquires a VEV. The $D$-terms fix its
length and leave its direction free. For $\sum_k C_k v_{69,k}\ne0$, we obtain $r_d=4$ and
$b_3=-1$. Along the kernel of this linear form, $I'$ instead gives
$r_d=3$ and $b_3=0$.

The VEV of $M_4$ pairs both $M_{13}$ doublets with $M_{12}$.
The $T_8$ pairing in $M_{76}M_{11}M_{69}$ gives a third mass.
The coupling $M_{65}M_{43}M_{69}$ uses the same ground states as
$\mu_2$ and gives a fourth for generic $v_{69}$. A fifth entry,
$M_{87}(M_{44}M_9)M_4M_{32}/M_s^2$, with $M_s$ the string scale, passes the current test.
Only $\kappa_1$ in \Cref{eq:fracmass} remains a candidate,
so $N_{\rm frac}\geq64$.

There is a price for improving the color running. Of the $382$
supports in \Cref{tab:flat}, $37$ allow the fractional count
to fall to $56$. Even with arbitrary VEV insertions, the current
test gives $r_d\leq2$ for $22$ of them and $r_d\leq3$ for the other
$15$. None of these $37$ can give $b_3<0$.

\subsection{Yukawa textures and flavor breaking}
\label{sec:branch-yuk}

On the branch~\eqref{eq:branch} both weak doublets in $M_{13}$ are
protected against masses with arbitrary insertions of the five VEVs.
Let $q=(M_{16},M_{17},M_{45})$, $\bar u_1=M_2$ and $\bar u_2=M_{24}$, as in \Cref{tab:c053-spectra}. Solving the
same charge equations for up-type couplings gives only five candidates,
\begin{align}
 W_u^{\rm cand}={}&y\,q_1(\bar u_1M_{13})+c_1 q_3 \bar u_2 M_{88}\nonumber\\
 &+\frac{1}{M_s}\left[
 c_2 q_1 \bar u_2 M_{87}M_{32}+c_3 q_2 \bar u_2 M_{76}M_{55}
 +c_4 q_3(\bar u_1M_{72})M_{65}\right]\,.
 \label{eq:uptexture}
\end{align}
The untwisted coupling $y$ in \Cref{eq:upcubic} gives a rank-one matrix for a 
Higgs direction entirely in $M_{13}$. The term proportional to $c_1$ involves $M_{88}$,
which pairs with $M_{11}$ through $\mu_1$.

The only candidate involving $q_2$ is proportional to $c_3$. Its
fields belong to $(U,T_2,T_8,T_6)$ and have total scalar charges
$\sum H=(1,1,2)$.
The single picture change therefore leaves the second plane untouched.
The $T_2$ and $T_6$ fields, $M_{24}$ and $M_{55}$, have equal current
charges, so \Cref{eq:ward} gives $c_3=0$. Changing the VEVs to
$I'$ lifts $M_{13}$ but leaves the same zero in the quark sector.
The only $q_2$ candidate is now $q_2\bar u_2M_{65}M_{69}/M_s$. Again
$\sum H=(1,1,2)$ and the two charged fields have $\mathcal J=+1$.
On both branches the second row thus vanishes for every light Higgs
direction, and $\operatorname{rank}Y_u\leq2$ to all orders in the
specified VEVs. Nonsingular field redefinitions preserve the rank bound.

This pattern is common in Model~1. Of the $382$ supports in
\Cref{tab:flat}, $370$ admit a candidate involving $q_2$ before
the current test. Only $78$ retain one afterwards. For the remaining
$304$ the second row is absent even before projection onto light
doublets. These include all five independent supports that allow
$r_d=4$ at cubic order. In the down-quark and charged-lepton sectors on $I$ and $I'$,
the same tests leave candidates for each quark doublet and each charged
antilepton multiplet. Their physical ranks also depend on the light
combinations of triplets and doublets.

\subsection{Color triplets and baryon number}
\label{sec:proton}

On $I$ both components of $M_3$ become heavy, so the untwisted
$M_1(M_2M_3)$ has zero projection onto three light antiquarks.
The other cubic candidate, $M_{24}M_{54}M_{67}$, has opposite
current charges in $T_2$ and $T_6$. Each of these fields carries
$N_L=\nicefrac18$, so the ground-state calculation does not fix this coupling.

We also tested the dimension-five local operators $\bar u\bar u\bar d\bar e$ and $qqq\ell$
at the orbifold point. None of the $121$ embeddings admits $\bar u\bar u\bar d\bar e$
under the gauge and sector tests. For $qqq\ell$, fourteen pass
these tests, but every candidate with positive integral $H$ sums
has an untwisted second plane and $\sum H_2=2$, which excludes it.

VEVs change this conclusion. On $I$, for instance,
$M_{17}M_{45}M_{45}M_{64}M_{55}/M_s^2$ is a candidate for
$qqq\ell$. All five candidates for $\bar u\bar u\bar d\bar e$
vanish. Four contain two identical antiquarks in an antisymmetric
color contraction. In the fifth, $(M_2M_{72})M_{24}M_{46}M_{33}/M_s^2$,
the two $T_2$ charges add and the current forbids the term.
On $I'$ a higher-order candidate survives. Proton decay also
depends on the projection onto light fields and on exchange of
massive triplets \cite{Gomez:1999kv}.

\subsection{Breaking the hidden gauge group}
\label{sec:hidden}

Can the fractional doublets themselves acquire a mass? So far we
have kept both hidden groups intact. Five more multiplets are neutral
under $G_{\rm SM}$ and the two internal \SU2 factors.
They are the bifundamental $M_6$, the two antisymmetric tensors
$M_7,M_8$ of the first hidden group and $M_{52},M_{85}$ of the second.
Each admits a VEV with vanishing non-Abelian $D$-terms. We take the
bifundamental proportional to the identity and each tensor proportional
to a unitary antisymmetric matrix.

If all $32$ types are turned on, the selection rules allow, through
degree five, a mass operator for every vector-like pair, including all
fractionally charged states. They equally allow masses for all Higgs
candidates, so keeping one Higgs pair light would require an additional
cancellation. Moreover, the nonzero cubic $M_5M_7M_8$ is the unique cubic
term containing $M_7$, so $\partial_{M_7}W\supset M_5M_8\neq0$ must be
canceled polynomially against higher-order terms supported by hierarchical
VEVs. Such hierarchies are a familiar and often welcome ingredient in flavor
model building, but whether $F$-flat VEVs with nonvanishing masses exist
depends on higher-point Wilson coefficients that we do not compute. To retain full analytical control without tuning
coefficients, we therefore also examine strict term-by-term
$F$-flatness.

We now allow any number of charge relations.
We form flavor singlets from distinct doublets, including distinct
copies, and impose both hidden center charges. The latter test
can overestimate mass ranks and discard flat directions. We also
include the odd-sector current charges of \Cref{app:flavor}.
To test arbitrary orders, we first separate the VEV products that
can occur in neutral monomials. For these we solve integer equations
with the finite charge congruences. A linear combination of the
Abelian charges bounds all remaining exponents. The example below
illustrates why no cutoff in operator degree is needed.
\enlargethispage{\baselineskip}

With these tests we find $121\,358$ supports with no perturbative
source, including $111\,253$ with at least one hidden VEV.
Of the full set, $243$ have a lower bound of $16$
fractional components and none has a smaller bound. On eleven of the
$243$, both $Y=0$ doublet multiplets have candidate masses. Two of
the eleven also allow four triplet masses. They differ only by the
presence of $M_{57}$. The counts refer to supports, with the same
grouping of copies as in \Cref{tab:flat}. They do not count
inequivalent vacua.

The smaller of these two supports has a particularly simple solution:
\begin{equation}\label{eq:hiddenbranch}
     I'' = (6,8,9,32,60,68,69,72)\,,\qquad 
 \zeta'' = (4,2,9,4,16,1,19,11)\,.
\end{equation}
Align $M_9$ and one copy of $M_{72}$ parallel, with squared norms
$9$ and $9$ in units of $\lambda_{\rm FI}$. The opposite orientation for
$M_{60}$ and the other copy gives $16+2=9+9$. The bifundamental
identifies the two hidden groups up to conjugation, and $M_8$ leaves
the compact symplectic group $\mathrm{USp}(4)$ unbroken.
Its center is generated by $(-\Id_4,-\Id_4)$, so the charge relation
\eqref{eq:center} still guarantees integral charge for color and
hidden singlets.

One can check $F$-flatness here without the general scan.
To do so, contract the rows of $Q_2,\ldots,Q_6$ in \Cref{eq:FI} with
$(11,2,-10,0,1)$ and multiply by eight. The resulting weights are
$(8,16,4,58,\allowbreak2,0,0,76)$. Only $M_{68}$ and $M_{69}$ have zero weight
and their charges are opposite. Thus for a given external field the
six positive weights bound the exponents, and the charge equations
fix $n_{68}-n_{69}$. One extra factor $M_{68}M_{69}$ adds
$(1,0,1)$ to the total $H$-charge without changing any congruence.
Testing zero and one such extra factor suffices. None of the $32$
possible derivatives has a source.

Writing only the field products, the two doublet masses can arise from
\begin{equation}\label{eq:mmasses}
 \frac{M_{95}^2 M_8(M_9 M_{60})}{M_s^2}\,,\qquad
 \frac{M_{79}^2 M_6^2 M_8(M_{60} M_{72})}{M_s^4}\,.
\end{equation}
The antisymmetric weak contraction is accompanied by an antisymmetric
hidden contraction. For the second term the two bifundamentals carry
the symplectic form to the other hidden group. Both products are
therefore symmetric in the two identical chiral fields.
Each term also passes the current test. The two odd-sector fields
contribute $+1/2$ each, canceling the charge $-1$ of $M_{60}$.

For the weak singlets the charge equations allow five disjoint
pairings, for instance $(M_{93},M_{20})$, $(M_{91},M_{80})$,
$(M_{22},M_{18})$, $(M_{19},M_{21})$ and $(M_{94},M_{89})$.
They first occur at degrees $3,4,6,7,9$, respectively, counting
all fields in the superpotential term. No sixth pair is possible on this support.
The columns $M_{90}$ and $M_{92}$ have no partners at any order.
The light states on the other side need not be individual fields,
since $M_{23}$ can mix through $M_{18}$ and $M_{20}$. If $r_f$
quartet pairs acquire mass, we have
\begin{equation}
\label{eq:frac-count}
   N_{\rm frac} = 72-8(r_f+r_m)\geq16\,,\qquad 
   r_f\leq5\,,\quad 
   r_m\leq2\,.
\end{equation}
Equality requires both doublet masses and a nonzero five-row minor.
The relevant higher-point and excited twist amplitudes remain to be computed.

The ordinary triplets and doublets are more predictive. The $M_3$
block again has rank two. The $T_8$ pairing in $M_{67}M_{14}M_{68}$
and \Cref{eq:central} raise $r_d$ to four for generic VEVs.
For doublets, $M_{76}M_{11}M_{69}$ gives a vector in the two-copy
space of $M_{76}$ that varies freely with $v_{69}$ by nondegeneracy
of the pairing. The nonzero coupling $M_{76}M_{44}M_{60}$ gives a
fixed direction in this space. They are generically independent.
Adding $M_{65}M_{43}M_{69}$ thus gives $r_L=3$. These cubic minors
remain nonzero for generic small VEVs since higher powers cannot
cancel their leading terms identically. For special $v_{69}$ a cubic entry can vanish. On $I''$ insertions
of $M_{68}M_{69}$ can dress it. The charge and current tests
allow no further independent rows, and again exclude the $q_2$
up-type Yukawa row.

The hidden running offers a useful check. The $20$ broken generators
eat all nonsinglets of $M_6\oplus M_8$. Each of $M_7,M_{52},M_{85}$
leaves a $\rep{5}$ of $\mathrm{USp}(4)$, and the same insertion test
admits no mass for any pair of these three. With $T(\rep{4})=\nicefrac12$
and $T(\rep{5})=1$, the one-loop coefficient below the induced
thresholds is
\begin{equation}
  b_{\mathrm{USp}(4)}=-9+3+N_{\rm frac}/8 \,.
\end{equation}
At the lower bound it is $-4$, and the hidden sector is
asymptotically free whenever $N_{\rm frac}<48$, that is, when at least four
quartet pairs acquire masses. With all $72$ components light, $b=+3$. If the
$\mathrm{USp}(4)$ confines, \Cref{eq:center} ensures that all bound states,
including those formed from the four quartets left at the lower bound, have integer charge.
Whether it confines, and whether gaugino condensation then generates a
superpotential for the axio-dilaton, depends on the three $\rep{5}$'s and the
light quartets, and requires a separate analysis.

\section{Discussion}
\label{sec:discussion}
Can a compactification with no untwisted Narain moduli still have
a nontrivial modular flavor symmetry? The example studied here illustrates
how this can happen. The order-sixteen rotation on the
quasicrystalline block leaves one complex plane on either side of
the string. On the right, a quarter-turn supplies exactly the angle
needed for $\mathcal N=1$ supersymmetry. On the left, the rational
roots provide two gauge factors. Gluing these planes to the rest
of the lattice ties the quarter-turn to the exchange of the two
factors in a residual modular $R$-symmetry.

The rational plane also helps determine the fate of the extra
matter. At the orbifold point Model~1 has three net families, six
vector-like pairs of down-type triplets and seven pairs of ordinary
weak doublets. On $I$ the untwisted Higgs candidates retain their
tree-level coupling to quarks. A current Ward identity allows only
two triplet masses, leaving $b_3=+1$. The same identity removes the
up-type Yukawa row of $q_2$ on all three branches, so one up-type quark
remains perturbatively massless. On $I'$ the Higgs candidates
become massive, and four triplet pairs generically decouple, so
$b_3=-1$. What decides the fourth mass is a coupling of three
twisted fields. Its norm is a signed sum over the quasicrystalline
lattice. Poisson summation turns it into a sum of positive terms,
settling at the same time whether a second weak-doublet pair
becomes massive on $I$.

The most promising controlled vacuum is $I''$. It retains the favorable
color running of $I'$ ($b_3=-1$) and breaks the hidden $\SU4^2$
to $\mathrm{USp}(4)$, whose center still ensures integer electric charge
for every color and hidden singlet at every string mass level. Because the
fundamental $\rep{4}$ of $\mathrm{USp}(4)$ is pseudoreal, every exotic
state, including all $72$ fractionally charged components that are already
vector-like with respect to $G_{\rm SM}$, becomes vector-like or real under
the full surviving gauge group. Both fractional weak doublets can then
acquire masses. Under strict term-by-term $F$-flatness, the selection
rules allow all but sixteen fractionally charged weak-singlet components to
become massive; whether they do depends on excited and higher-point twist
amplitudes. At this lower bound the hidden one-loop coefficient is
$b_{\mathrm{USp}(4)}=-4$, and the hidden group is asymptotically free as long
as at least four quartet pairs are massive. Two mechanisms might remove the
residual states. If we relax term-by-term flatness to polynomial $F$-term
cancellations with hierarchical VEVs, the selection rules admit masses for all
vector-like exotics by degree five, although they then also admit masses for
all Higgs candidates. Such VEV hierarchies are frequently useful for fermion
mass textures. Alternatively, the hidden $\mathrm{USp}(4)$ may confine the
surviving quartets into integrally charged bound states. Establishing either
mechanism, and the role of gaugino condensation in stabilizing the
axio-dilaton and breaking supersymmetry, requires computations beyond this
work.

Our analysis leaves two concrete directions for future work. First, while
the right-moving current enforces $\rank Y_u \le 2$ on $I$, $I'$ and $I''$
(and on $304$ of the $382$ hidden-preserving supports, with $12$ excluded
by initial selection rules and $292$ by the current Ward identity), the
remaining $78$ supports are the natural place to search for a full-rank
up-type Yukawa matrix once a light Higgs combination is identified.
Second, computing the excited and higher-point twist amplitudes on $I''$,
together with a dedicated study of non-perturbative hidden-sector
dynamics and moduli stabilization, will further clarify the low-energy
phenomenology of these rigid mixed crystal--quasicrystal vacua.

More broadly, Model~1 should be read as an illustration. The tools used
here, namely coset traces on fixed lattices, the current of the
rational plane and the factorization of three-twist couplings, apply to
any indecomposable mixed background. Such backgrounds open a largely
unexplored region of the landscape of asymmetric heterotic orbifolds,
which shall be further examined in detail elsewhere.

\section*{Acknowledgments}
This work was partly supported by UNAM-PAPIIT IN117226. The work of X-G.L. is supported by
Universidad Nacional Aut\'onoma de M\'exico Postdoctoral Program (POSDOC).
While the ideas, methods and algorithms presented in this work were conceived and developed by the authors,
we acknowledge the use of Claude and ChatGPT to assist with routine tasks and some calculations, all of which were independently verified by the authors.

\appendix
\crefalias{section}{appendix}
\section{Worldsheet modular invariance and insertion phases}
\label{app:modular}

In this appendix, we derive the vector-valued modular recurrence that
generates the $255$ nontrivial blocks of \Cref{eq:partition}
from the four untwisted seeds.

The four $\SL{2,\ZZ}$ orbits of nonzero pairs $(a,b)$ are labeled by
$\nu=\gcd(a,b,16)\in\{1,2,4,8\}$ and have sizes $192,48,12,3$. For
$\nu=1,2$ the fixed lattice is $I_{\nu}=L_+$. For $\nu=4,8$ it is the
index-two overlattice of $L_+\perp L_-$ obtained by adjoining half the
sum of the four rational roots. Using these roots as coordinates for
half-lattice cosets, the discriminant groups are represented by
\begin{equation}\label{eq:disc}
 \begin{array}{c|llll}
 \nu=1,2 &(0,0)&(0,1)&(1,0)&(1,1)\\
 \nu=4,8 &(0,0,0,0)&(0,0,1,1)&(0,1,0,1)&(0,1,1,0)
 \end{array}
\end{equation}
where the second row is the even-parity subgroup of $(\ZZ_2)^4$
modulo $(1,1,1,1)$. We use the roots $(\alpha^+_1,\alpha^+_2,\alpha^-_1,\alpha^-_0)$
of \Cref{eq:roots8} in this order.
The discriminant pairing is
$(\gamma,\gamma')=\frac12\sum_i s_i\gamma_i\gamma_i'\bmod1$, with
$s_i=+1$ for the two left roots and $s_i=-1$ for the two right roots
(when present). On the column vector $\mathbf c$ of coset
coefficients, Poisson resummation and evenness of $I_{\nu}$ give
\begin{equation}\label{eq:STfinite}
 (\mathcal D_{\mathsf S})_{\gamma',\gamma}
   =\tfrac12 e\bigl(-(\gamma,\gamma')\bigr),\qquad
 (\mathcal D_{\mathsf T})_{\gamma',\gamma}
   =\delta_{\gamma'\gamma}\,e\bigl((\gamma,\gamma)/2\bigr),
\end{equation}
where $(\gamma,\gamma)$ is the norm of a coset representative modulo $2\ZZ$.

For an oscillator plane with angles $(x,y)$ set $\tilde x:=x-1/2$,
$\tilde y:=y+1/2$, and let $\varpi(x,y)=0$ for $x\neq0$ and
$\varpi(0,y)=y/2-1/4$ for $y\neq0$, which tracks the omitted zero-mode
factor in \Cref{eq:bosonblock}. If the plane is rotated by the twist,
the insertion, or both, its phase under $\sigma\in\{\mathsf S,\mathsf T\}$ is
\begin{align}
 (\tilde x',\tilde y';m_\sigma)&=
 \begin{cases}
  (\tilde x,\tilde y+\tilde x-1/2;\;1/24+\tilde x(\tilde x-1)/2),
       &\sigma=\mathsf T,\\
  (\tilde y,-\tilde x;\;-\tilde x\tilde y),&\sigma=\mathsf S,
 \end{cases}\nonumber\\
 f_\sigma(x,y)&=\tilde x\tilde y+m_\sigma-(x'-1/2)\tilde y'
                      +\varpi(x,y)-\varpi(x',y'),              \label{eq:phasebis}
\end{align}
with $x':=\{\tilde x'+1/2\}$ and $y':=\{\tilde y'-1/2\}$. Let
$(u,v)=(a,b+a)$ for $\sigma=\mathsf T$ or $(b,-a)$ for $\sigma=\mathsf S$ be the raw
image sector, with reduction $(a',b')\in\{0,\ldots,15\}^2$. The gauge
and fermion theta sums contribute the reduction phase
$F_{\rm red}=\Delta\bigl[(v-b')a'-\tfrac12(uv-a'b')\bigr]$, and the
recurrence reads
\begin{equation}\label{eq:recurrence}
 \mathbf c(a',b')=
 \sqrt{\frac{z(a,b)}{z(a',b')}}\,
 e\bigl(F_\sigma(a,b)\bigr)\,\mathcal D_\sigma\mathbf c(a,b),\qquad
 F_\sigma=\sum_{\text{moved }L} f_\sigma
                  -\sum_{\text{moved }R} f_\sigma
                  +F_{\rm red}-\tfrac1{12}
                     \boldsymbol 1_{\sigma=\mathsf T}\boldsymbol 1_{\nu<4},
\end{equation}
where the last term is the phase of the fixed left-moving plane for
$\nu=1,2$ and the positive prefactor accounts for the zero-mode factors,
\begin{equation}\label{eq:zerofactor}
 z(a,b)=\begin{cases}
   \det{}'(\Id_{12}-\widehat\Theta^{\nu}), & a=0,\\
   2, & a\ne0,\ 4\mid a,\ b\text{ odd},\\
   4, & a\ne0,\ 4\mid a,\ b\equiv 2\pmod 4,\\
   1, & \text{otherwise}.
 \end{cases}
\end{equation}
Here $\det{}'$ is the product of the nonzero eigenvalues, i.e.\ the
determinant on the subspace moved by $\widehat\Theta^{\nu}$.
Starting from $\mathbf c(0,\nu)=(1,0,0,0)^T$, the recurrence is
consistent around every closed loop of the orbit graph and
yields, for example,
$\mathbf c(1,0)=(1,1,1,1)^T$, $\mathbf c(8,0)=(8,8,8,8)^T$,
$\mathbf c(1,1)=(e(27/32),e(3/32),e(3/32),e(11/32))^T$,
$\mathbf c(4,1)=(\sqrt2\,e(3/8),0,0,0)^T$ and
$\mathbf c(4,2)=(0,0,0,2\,e(1/4))^T$.

\section{Modular symmetry and the current selection rule}
\label{app:flavor}

Although the twist freezes the untwisted moduli, its normalizer still
acts on the fields \cite{GrootNibbelink:2017luf,Baur:2019kwi,Nilles:2020kgo,Baur:2024qzy,Liu:2026ibz}.
We summarize the group calculation and derive the current charges
needed in \Cref{sec:vacua}.

\subsection*{Symmetries of the orbifold}

The nonzero Smith factors of $\Id-\widehat\Theta$ are all one, so
there are no independent fractional translations in the moving
directions. In Model~1 the quantum symmetry itself overlaps with a
gauge transformation. For $t_0=(e_3-e_1\,;\,0^8)$ in the gauge lattice,
$t_0\cdot V=1/16$, whence $e(t_0\cdot P_{\rm sh})=e(a/16)$ on $T_a$.
The $\ZZ_{16}^Q$ grading is useful for organizing masses but imposes
no extra condition once gauge momenta are conserved.

The centralizer and normalizer of $\mathcal P$ in $F_x$ have orders $256$
and $512$. Dividing by the left gauge Weyl group
$W(L_+)$ and the point group yields
\begin{equation}
 C_{F_x}(\mathcal P)/\langle W(L_+),\mathcal P\rangle\simeq\ZZ_4,\qquad
 N_{F_x}(\mathcal P)/\langle W(L_+),\mathcal P\rangle\simeq \mathrm{D}_8 ,
\end{equation}
where $\mathrm D_8$ is the dihedral group of order eight.
The generator $s$ is the simultaneous root exchange and quarter-turn
in \Cref{eq:glue8}. It multiplies the superspace coordinate by
$e(1/8)$ and the superpotential by $e(1/4)$. A reflection $h$ inverts
the twist and, with gauge conjugation and spacetime parity, defines
$\mathcal{CP}$. On untwisted states the lifts obey
$\widetilde s^{\,4}=Z_L(-1)^{F_{\rm st}}$ and
$\widetilde h\widetilde s\widetilde h^{-1}=Z_L\widetilde s^{-1}$,
where $Z_L$ is the diagonal center of the two rational
$\SU2$ factors and $F_{\rm st}$ is spacetime fermion number. Modulo this center the spin lift induces
a $\ZZ_8^R$ action.

\subsection*{Which twisted states can couple?}

In the parent theory, with $V_p$ the vertex operator of internal momentum $p$, $J_i=V_{\alpha^-_i}+V_{-\alpha^-_i}$ are right-moving currents.
Since $q_\Theta(\alpha^-_i)=1$, the twist exchanges $J_0$ and $-J_1$.
Thus $J_0-J_1$ is single-valued even around odd twists. Deforming
its contour on the sphere gives
\begin{equation}\label{eq:ward}
 \left(\sum_{r}\mathcal J_{r}\right)
 \left\langle\prod_{r}\mathcal V_{r}\right\rangle=0 ,
\end{equation}
where $\mathcal J_{r}$ is the charge under $J_0-J_1$ of the full vertex operator $\mathcal V_{r}$ of the $r$th field. We use this condition at $\sum H_2=1$, when no picture change
inserts a second-plane derivative. For zero right-moving momentum
the rational vacuum in $U,T_4,T_8,T_{12}$ carries no current charge.

The sign of each charge can be read off from a nonzero coset trace.
For $\widehat\Theta^a$ of order $N_a$ the zero modes $U_a(p)$, $p\in\Lambda$, acting on the ground states of $T_a$, satisfy
$U_a(p)U_a(p')=e(\mathsf b_a(p,p'))U_a(p+p')$, with the standard phase \cite{Bakalov:2004km,Gemunden:2019tpg}
\begin{equation}\label{eq:twisted-product}
 \mathsf b_a(p,p')=\tfrac12 p^T\widehat\eta_{<}p'-
 \sum_{n=1}^{N_a-1}\left(\frac{n}{2N_a}-\frac14\right)(\widehat\Theta^{an}p,p').
\end{equation}
For $a=2,6$ the trace $c_0(a,1)$ vanishes, whereas
$c_{(1,1)}(a,1)=2e(\varrho_a/32)$ with $(\varrho_2,\varrho_6)=(6,2)$.
In each coset the ground space is two-dimensional, $D_a=2$, so a trace of
modulus two means that $\widetilde\Theta$ acts on the two ground states of the coset $(1,1)$ as the phase $e(\varrho_a/32)$ times the identity.
The glue vector $p_{\rm g}=-\widehat e_{10}$ has invariant projection
$(\alpha^+_1+\alpha^+_2)/2$, $\widehat\Theta p_{\rm g}=p_{\rm g}+\alpha^-_1$, $q_\Theta(p_{\rm g})=0$
and $\mathsf b_a(p_{\rm g},\alpha^-_1)=1/2\bmod1$. Hence,
\begin{equation}\label{eq:coset-twist}
 U_a(p_{\rm g})^{-1}\widetilde\Theta U_a(p_{\rm g})=-U_a(\alpha^-_1)\widetilde\Theta .
\end{equation}
On the line with eigenvalue $e(-j/32)$ in the trivial coset, $j=32\varphi\bmod32$, this implies
$U_a(\alpha^-_0)=-U_a(\alpha^-_1)=e((\varrho_a+j)/32)$. Normalizing the difference
current to $\mathcal J=U_a(\alpha^-_0)/\ii$ in these sectors yields, for the state of $T_a$ with label $j$,
\begin{equation}
 \mathcal J(2,18)=\mathcal J(6,22)=-1,\qquad
 \mathcal J(2,2)=\mathcal J(6,6)=+1 .
\end{equation}

For odd $a$, $c_{(1,1)}(a,1)/c_0(a,1)=-1$ and
$\mathsf b_a(p_{\rm g},\alpha^-_1)=a/4\bmod1$, so $U_a(\alpha^-_1)=-e(a/4)$.
In both cases $U_a(-\alpha^-_i)=U_a(\alpha^-_i)$. The twisted normal-ordering
factor of a right root with orbit length $n$ is
$n^{-1}\prod_{m=1}^{n-1}|1-e(m/n)|^{(\alpha^-_i,\widehat\Theta^{am}\alpha^-_i)_R/2}=1/(2n)$,
since only the opposite root contributes. Going from $n=2$ to $4$
therefore halves the residue. We obtain $\mathcal J=+1/2$ for
$a=1\bmod4$ and $-1/2$ for $a=3\bmod4$. In particular, two
$M_{79}$ or two $M_{95}$ insertions cancel the charge $-1$ of
$M_{60}$ in \Cref{eq:mmasses}.

For a cubic coupling in which one field contributes the untwisted internal identity, the remaining
two ground states pair at $j+j'=16\bmod32$ since $8\Delta=19/2$.
In particular, the $T_8$ labels are $(0,8,8,16,20,24,24,28)$.
The two-copy spaces at $8$ and $24$ each pair nondegenerately with
themselves. The $j=16$ state of $T_4$ pairs with the unique $j=0$
state of $T_{12}$. For three twisted fields, deciding whether an
allowed coupling is present requires the four-point function of \Cref{app:sew}.

\section{The three-twist coupling from a four-point function}
\label{app:sew}

The selection rules of \Cref{app:flavor} only tell us whether a coupling of three twisted fields is allowed. To show that it is actually nonzero, we compute a quantity that does not depend on how the degenerate states are chosen. Let $\mathcal O_2$ and $\mathcal O_6$ be the
internal bosonic ground states in $T_2$ and $T_6$ with
$(j_2,j_6)=(2,22)$ or $(18,6)$ and zero invariant momentum.
Normalize all two-point functions to one. The leading coefficient
as $z\to1^-$ in
\begin{equation}
 \langle \mathcal O_6^\dagger(\infty)\,\mathcal O_6(1)\,\mathcal O_2(z,\bar z)\,\mathcal O_2^\dagger(0)\rangle\,,
 \qquad 
 0 < z = \bar z < 1 \,,
\end{equation}
after stripping the ground-state power, is $\|C\|^2:=\sum_k|C_k|^2$
in an orthonormal basis of $T_8$. Radial conjugation pairs the two three-point
functions, so the coefficient is a norm. Only $j_8=24$ enters. Indeed, the
nonbosonic insertion labels add before reduction of the sector
($2+6=8$), so that $j_2+j_6=24$ for the intermediate state. Its dual
has $16-24=24\bmod32$. Equivalently, the external gauge weights and
fermion charges in each of the four couplings below fuse to the
conjugate of the third vertex. The invariant momenta in the leading
term vanish. There are exactly two such states.

\subsection*{The untwisted channel}

Near $z=0$ the intermediate momentum belongs to $\Lambda_0=L_+^\perp\cap
\Lambda$. Its coefficient contains diagonal matrix elements $u_a(p)$
of $U_a(p)$ for $a=2,6$. Anticommutation with $U_a(\alpha^-_1)$ makes them
zero if $(p,\alpha^-_1)$ is odd. The sublattice $K\perp L_-$ pairs evenly with $\alpha^-_1$. It has index two in $\Lambda_0$, and $\widehat e_4+\widehat e_5+\widehat e_6\in\Lambda_0$ pairs oddly, so $K\perp L_-$ is the whole even-pairing sublattice.
On this sublattice the operators preserve the two eigenlines and $|u_a|=1$.
With positive real oscillator normalizations the remaining phase is
\begin{equation}\label{eq:chi7}
 \chi(p)=(-1)^{(p,p)/2}\overline{u_2(p)}\,u_6(p).
\end{equation}
To see the spin sign, map the inner three-point function with
insertions at $(\infty,1,0)$ by $z\mapsto1-1/z$. The intermediate bra
becomes the adjoint vertex at one. For the outer three-point function
$z\mapsto1-z$ brings the momentum vertex to one with derivative $-1$,
giving $e((h_p-\bar h_p)/2)$. The twists have canceling external
phases in the normalization by the identity channel. On each $\alpha^-_i$
the opposite current charges give $\chi(\alpha^-_i)=1$. The phase
factorizes between $L_-$ and $K$ by \Cref{eq:twisted-product}.

The continuation requires the oscillator block.
Orient each complex chiral plane on $K$ so the twists at $z,1$ are
$\theta_1,\theta_2=1/8,3/8$ in either order. Write $G(z)={}_2F_1(\theta_1,\theta_2;1;z)$.
For chiral momentum of squared length $|p|^2$ the block is
\begin{equation}
 \frac{z^{-\theta_1(1-\theta_1)}(1-z)^{-\theta_1\theta_2}}{G(z)}\,w(z)^{|p|^2/2}\,,\qquad
 \frac{\dd\log w}{\dd z}=\frac{1}{z(1-z)^{\theta_1+\theta_2}G(z)^2}\,.
\end{equation}
These are the free-boson two-angle blocks of
Ref.~\cite{Anastasopoulos:2011gn}. We use only the chiral
oscillator solution. Sewing the untwisted Fock spaces fixes the
momentum sum and its phases here. In particular, the current Ward
identities fix all oscillator descendants at fixed momentum, and the
normal-ordering constants are included in $w$. With
$F_{\theta_1,\theta_2}(z)={}_2F_1(\theta_1,\theta_2;\theta_1+\theta_2;1-z)$, the period ratio is
\begin{equation}
 -2\log w=\frac{\mathrm B(\theta_1,\theta_2)F_{\theta_1,\theta_2}(z)}{G(z)}
 +\frac{\mathrm B(1-\theta_1,1-\theta_2)F_{1-\theta_1,1-\theta_2}(z)}
 {{}_2F_1(1-\theta_1,1-\theta_2;1;z)} \,.
\end{equation}
At zero, $\log(w/z)$ tends to
$\tfrac12\sum_{i=1,2}[\psi(\theta_i)+\psi(1-\theta_i)-2\psi(1)]$, as required
by the two twisted matrix elements. At one, Gauss summation gives
\begin{equation}
 G(1)=\frac{\sqrt\pi}{\Gamma(7/8)\Gamma(5/8)},\qquad
 -\log w(1)=\tfrac\pi2(\cot\pi \theta_1+\cot\pi \theta_2)=\pi\sqrt2 \,.
\end{equation}
On the single right-moving rational plane $\theta_1=\theta_2=\nicefrac12$. Writing
$F(z)={}_2F_1(1/2,1/2;1;z)$ gives $w=\exp[-\pi F(1-z)/F(z)]$.
The $L_-$ sum $\sum_{m,n\in\ZZ}w^{m^2+n^2}=F(z)$ cancels the
oscillator denominator exactly. The two left and two right complex
planes on $K$ therefore give
\begin{equation}
\label{eq:norm7}
 \|C\|^2=G(1)^{-4}\sum_{p\in K}\chi(p)
 \exp[-\pi\cH(p,p)/\sqrt2]\,,\qquad
 \cH(p,p)=p_L^2+p_R^2 \,.
\end{equation}

\subsection*{Fixing the sign and proving positivity}

Put $\mathsf{g}=\widehat\Theta^2|_K$, so $\mathsf{g}^4=-\Id$. For $p=\sum_ip_i\widehat e_i$ set $X=p_1+p_2$ and $Y=p_7+p_8+p_9$ modulo two.
\Cref{eq:twisted-product} implies
\begin{equation}
 \frac{\chi(p+p')}{\chi(p)\chi(p')}
 =(-1)^{((\Id+\mathsf{g}^2)p,p')}=(-1)^{X(p)Y(p')+Y(p)X(p')} \,.
\end{equation}
The first equality uses $(\Id-\mathsf{g}^3)^{-1}-(\Id-\mathsf{g})^{-1}=-\mathsf{g}^2$. The second equality can be
checked on the basis $\widehat e_1,\widehat e_2,\widehat e_3,\allowbreak \widehat e_7,\widehat e_8,\widehat e_9,\allowbreak \widehat e_5+\widehat e_6+\widehat e_{10},\allowbreak
\widehat e_{11}+\widehat e_{12}-\widehat e_{10}$ of $K$. The twist interchanges $X,Y$.
The signs of its lift cancel in \Cref{eq:chi7}, so $\chi$ differs
from $(-1)^{XY}$ by a character of $K/(\Id-\widehat\Theta)K$.
This group has order two and is generated by $\widehat e_9$.

The sign on this generator matters. Put $p_0=\widehat e_9+\alpha^-_0$ and take
$y_2=\widehat e_5$, $y_6=-\widehat e_6-\widehat e_7-\widehat e_8-\widehat e_9-\widehat e_{10}$. Then
$(\widehat\Theta^a-\Id)y_a=p_0$ and $y_6-y_2\in K$.
Repeating \Cref{eq:coset-twist} for the $a$th power yields
\begin{equation}
 \frac{c_\gamma(a,a)}{c_0(a,a)} = e(\omega_a)u_a(p_0)\,,\qquad
 \omega_a=\tfrac12\sum_{n=0}^{a-1}q_\Theta(\widehat\Theta^{n} y_a)-\mathsf b_a(y_a,p_0)\bmod1 \,,
\end{equation}
where $\gamma=(0,1)$ is the common invariant coset. The $\mathsf T$
transformation takes $c_0(a,0)=c_\gamma(a,0)=2$ to $c_\gamma(a,a)$, so \Cref{eq:STfinite} gives
$c_\gamma(a,a)/c_0(a,a)=e((\gamma,\gamma)/2)=\I$. This is the same for $a=2$ and $a=6$, so that
$e(\omega_2)u_2(p_0)=e(\omega_6)u_6(p_0)$. 
Substituting directly, we find $\omega_2=\nicefrac12$, $\omega_6=0$, and hence $\overline{u_2(p_0)}\,u_6(p_0)=-1$.
Since $p_0^2=-2$, the spin sign cancels this minus sign. Thus
$\chi(\widehat e_9)=\chi(p_0)=1$ and $\chi(p)=(-1)^{X(p)Y(p)}$.

Let $\vartheta_{ij}$ denote the unsigned sum in \Cref{eq:norm7}
restricted to $(X,Y)=(i,j)$. The kernel of both parities is
$(\Id-\mathsf{g}^2)K^*$, as follows by inclusion on the dual basis and index
four. The map $\Id-\mathsf{g}^2$ doubles squared lengths in $\cH$. Poisson
summation on $K$, of covolume two, therefore yields
\begin{equation}
 \sum_{i,j}\vartheta_{ij}
 =2\sum_{p\in K^*}\exp[-\pi\sqrt2\,\cH(p,p)]=2\vartheta_{00}\,.
\end{equation}
Here $K^*$ is the dual with respect to the Narain pairing: the sign flip of the right-movers preserves $\cH$ and maps $K^*$ to the dual with respect to $\cH$. Eliminating
$\vartheta_{11}$ leads to the desired result,
\begin{equation}\label{eq:positive7}
 \|C\|^2= \frac{2(\vartheta_{01}+\vartheta_{10})}{G(1)^4}>0\,.
\end{equation}
Numerically, both sums equal $0.560242$ to six digits, so that
$\|C\|^2\simeq1.35554$. This is the internal bosonic norm in unit
two-point normalization. It applies to $M_{25}M_{66}M_{69}$,
$M_{76}M_{43}M_{55}$, $M_{65}M_{43}M_{69}$ and $M_{76}M_{44}M_{60}$.
Each has a zero-sum triple of gauge weights, total scalar charges
$(1,1,1)$ and no oscillator excitations. The norm does not determine
the components in an arbitrary copy basis or a canonically normalized
four-dimensional Yukawa coupling.

\section{Complete massless spectrum of Model 1}
\label{app:spectra}

\Cref{tab:c053-spectra} lists the universal axio-dilaton $S$
and the $95$ records $M_i$ of \Cref{sec:massless}. The multiplicity
$m$ counts copies of each representation. The fields $d_i,\bar\ell_i$
are the vector-like partners of $\bar d_i,\ell_i$, and $m_i$ denote
$Y=0$ weak doublets. The color and weak singlets $s_i$ and $f_i$
are respectively neutral and charged under the other non-Abelian
factors. Their superscripts indicate $Y=0,\pm\nicefrac12$.
With $Q_i=t_i\cdot P_{\rm sh}$ in the basis of \Cref{eq:U1basis}, we have
\begin{equation}
 6Y=Q_1-3(Q_2+Q_3+Q_4)\,,\qquad
 Q_{\rm anom}=-2Q_1-4Q_2-6Q_3+8Q_4+5Q_5+9Q_6 \,.
\end{equation}
In counting VEV supports, we group $(28,29)$, $(30,31)$, $(49,50)$
and $(81,82)$ by their common sector and gauge representation,
while the current selection rule of \Cref{app:flavor} still distinguishes their insertion phases.

\begingroup\small\setlength{\tabcolsep}{2.1pt}\setlength{\LTcapwidth}{0.95\textwidth}\renewcommand{\arraystretch}{1.1}
\begin{longtable}{lllrccrrrrrrrr}
\caption{Complete sector-resolved massless chiral spectrum of Model 1, including the six Abelian charges $32(Q_1,\ldots,Q_6)$ in the basis~\eqref{eq:U1basis}, the left-moving oscillator number $16N_L$, and the insertion phase $32\varphi\bmod32$. The column $G_{\rm SM}$ displays the SM gauge quantum numbers as $(\SU3_C,\SU2_L)_Y$, and $G_{\rm hidden}$ those under the hidden gauge factors $(\SU2',\SU4_1,\SU4_2,\SU2_+,\SU2'_+)$.}\label{tab:c053-spectra}\\
\toprule
 & & & & & & \multicolumn{6}{c}{$32Q_i$} & & \\ \cmidrule(lr){7-12}
Sector & Field & Record & $m$ & $G_{\rm SM}$ & $G_{\rm hidden}$ & $1$ & $2$ & $3$ & $4$ & $5$ & $6$ & $16N_L$ & $32\varphi$ \\
\midrule\endfirsthead
\multicolumn{14}{c}{\tablename~\thetable\ (continued)}\\
\toprule
 & & & & & & \multicolumn{6}{c}{$32Q_i$} & & \\ \cmidrule(lr){7-12}
Sector & Field & Record & $m$ & $G_{\rm SM}$ & $G_{\rm hidden}$ & $1$ & $2$ & $3$ & $4$ & $5$ & $6$ & $16N_L$ & $32\varphi$ \\
\midrule\endhead
\midrule\multicolumn{14}{r}{Continued on the next page}\\\endfoot
\bottomrule\endlastfoot
$U$ & $S$ & & 1 & $(\rep{1},\rep{1})_{0}$ & $(\rep{1},\rep{1},\rep{1},\rep{1},\rep{1})$ & $0$ & $0$ & $0$ & $0$ & $0$ & $0$ & $0$ & $0$ \\
\addlinespace[2.5pt]
$U$ & $\bar d_{1}$ & $M_{1}$ & 1 & $(\crep{3},\rep{1})_{1/3}$ & $(\rep{1},\rep{1},\rep{1},\rep{1},\rep{1})$ & $-32$ & $0$ & $0$ & $-32$ & $0$ & $0$ & $0$ & $0$ \\
$U$ & $\bar u_{1}$ & $M_{2}$ & 1 & $(\crep{3},\rep{1})_{-2/3}$ & $(\rep{2},\rep{1},\rep{1},\rep{1},\rep{1})$ & $16$ & $16$ & $16$ & $16$ & $0$ & $0$ & $0$ & $0$ \\
$U$ & $\bar d_{2}$ & $M_{3}$ & 1 & $(\crep{3},\rep{1})_{1/3}$ & $(\rep{2},\rep{1},\rep{1},\rep{1},\rep{1})$ & $16$ & $-16$ & $-16$ & $16$ & $0$ & $0$ & $0$ & $0$ \\
$U$ & $s_{1}^{0}$ & $M_{4}$ & 1 & $(\rep{1},\rep{1})_{0}$ & $(\rep{1},\rep{1},\rep{1},\rep{1},\rep{1})$ & $0$ & $0$ & $-32$ & $32$ & $0$ & $0$ & $0$ & $0$ \\
$U$ & $s_{2}^{0}$ & $M_{5}$ & 1 & $(\rep{1},\rep{1})_{0}$ & $(\rep{1},\rep{1},\rep{1},\rep{1},\rep{1})$ & $0$ & $0$ & $0$ & $0$ & $64$ & $-64$ & $0$ & $0$ \\
$U$ & $f_{1}^{0}$ & $M_{6}$ & 1 & $(\rep{1},\rep{1})_{0}$ & $(\rep{1},\rep{4},\rep{4},\rep{1},\rep{1})$ & $0$ & $0$ & $0$ & $0$ & $32$ & $32$ & $0$ & $0$ \\
$U$ & $f_{2}^{0}$ & $M_{7}$ & 1 & $(\rep{1},\rep{1})_{0}$ & $(\rep{1},\rep{6},\rep{1},\rep{1},\rep{1})$ & $0$ & $0$ & $0$ & $0$ & $-64$ & $0$ & $0$ & $0$ \\
$U$ & $f_{3}^{0}$ & $M_{8}$ & 1 & $(\rep{1},\rep{1})_{0}$ & $(\rep{1},\rep{6},\rep{1},\rep{1},\rep{1})$ & $0$ & $0$ & $0$ & $0$ & $0$ & $64$ & $0$ & $0$ \\
$U$ & $f_{4}^{0}$ & $M_{9}$ & 1 & $(\rep{1},\rep{1})_{0}$ & $(\rep{2},\rep{1},\rep{1},\rep{1},\rep{1})$ & $-48$ & $-16$ & $16$ & $-16$ & $0$ & $0$ & $0$ & $0$ \\
$U$ & $\bar e_{1}$ & $M_{10}$ & 1 & $(\rep{1},\rep{1})_{1}$ & $(\rep{2},\rep{1},\rep{1},\rep{1},\rep{1})$ & $48$ & $-16$ & $-16$ & $-16$ & $0$ & $0$ & $0$ & $0$ \\
$U$ & $\ell_{1}$ & $M_{11}$ & 1 & $(\rep{1},\rep{2})_{-1/2}$ & $(\rep{1},\rep{1},\rep{1},\rep{1},\rep{1})$ & $-48$ & $16$ & $-16$ & $16$ & $0$ & $0$ & $0$ & $0$ \\
$U$ & $\ell_{2}$ & $M_{12}$ & 1 & $(\rep{1},\rep{2})_{-1/2}$ & $(\rep{2},\rep{1},\rep{1},\rep{1},\rep{1})$ & $0$ & $0$ & $32$ & $0$ & $0$ & $0$ & $0$ & $0$ \\
$U$ & $\bar\ell_{1}$ & $M_{13}$ & 1 & $(\rep{1},\rep{2})_{1/2}$ & $(\rep{2},\rep{1},\rep{1},\rep{1},\rep{1})$ & $0$ & $0$ & $0$ & $-32$ & $0$ & $0$ & $0$ & $0$ \\
$U$ & $d_{1}$ & $M_{14}$ & 1 & $(\rep{3},\rep{1})_{-1/3}$ & $(\rep{1},\rep{1},\rep{1},\rep{1},\rep{1})$ & $32$ & $0$ & $32$ & $0$ & $0$ & $0$ & $0$ & $0$ \\
$U$ & $d_{2}$ & $M_{15}$ & 1 & $(\rep{3},\rep{1})_{-1/3}$ & $(\rep{1},\rep{1},\rep{1},\rep{1},\rep{1})$ & $32$ & $32$ & $0$ & $0$ & $0$ & $0$ & $0$ & $0$ \\
$U$ & $q_{1}$ & $M_{16}$ & 1 & $(\rep{3},\rep{2})_{1/6}$ & $(\rep{1},\rep{1},\rep{1},\rep{1},\rep{1})$ & $-16$ & $-16$ & $-16$ & $16$ & $0$ & $0$ & $0$ & $0$ \\
$U$ & $q_{2}$ & $M_{17}$ & 1 & $(\rep{3},\rep{2})_{1/6}$ & $(\rep{1},\rep{1},\rep{1},\rep{1},\rep{1})$ & $-16$ & $16$ & $-16$ & $-16$ & $0$ & $0$ & $0$ & $0$ \\
\addlinespace[2.5pt]
$T_{1}$ & $f_{1}^{-}$ & $M_{18}$ & 1 & $(\rep{1},\rep{1})_{-1/2}$ & $(\rep{1},\rep{1},\crep{4},\rep{1},\rep{1})$ & $6$ & $4$ & $6$ & $24$ & $28$ & $12$ & $1$ & $5$ \\
$T_{1}$ & $f_{1}^{+}$ & $M_{19}$ & 1 & $(\rep{1},\rep{1})_{1/2}$ & $(\rep{1},\rep{1},\crep{4},\rep{1},\rep{1})$ & $6$ & $4$ & $-26$ & $-8$ & $28$ & $12$ & $0$ & $5$ \\
$T_{1}$ & $f_{2}^{-}$ & $M_{20}$ & 1 & $(\rep{1},\rep{1})_{-1/2}$ & $(\rep{1},\rep{1},\rep{4},\rep{1},\rep{1})$ & $6$ & $4$ & $6$ & $24$ & $-36$ & $12$ & $0$ & $5$ \\
$T_{1}$ & $f_{3}^{-}$ & $M_{21}$ & 1 & $(\rep{1},\rep{1})_{-1/2}$ & $(\rep{1},\rep{4},\rep{1},\rep{1},\rep{1})$ & $6$ & $4$ & $6$ & $24$ & $-4$ & $-20$ & $2$ & $5$ \\
$T_{1}$ & $f_{2}^{+}$ & $M_{22}$ & 1 & $(\rep{1},\rep{1})_{1/2}$ & $(\rep{1},\rep{4},\rep{1},\rep{1},\rep{1})$ & $6$ & $-28$ & $6$ & $-8$ & $-4$ & $-20$ & $0$ & $5$ \\
$T_{1}$ & $f_{3}^{+}$ & $M_{23}$ & 1 & $(\rep{1},\rep{1})_{1/2}$ & $(\rep{1},\rep{4},\rep{1},\rep{1},\rep{1})$ & $6$ & $4$ & $-26$ & $-8$ & $-4$ & $-20$ & $1$ & $5$ \\
\addlinespace[2.5pt]
$T_{2}$ & $\bar u_{2}$ & $M_{24}$ & 1 & $(\crep{3},\rep{1})_{-2/3}$ & $(\rep{1},\rep{1},\rep{1},\rep{1},\rep{1})$ & $-20$ & $8$ & $12$ & $16$ & $-8$ & $24$ & $2$ & $2$ \\
$T_{2}$ & $\bar d_{3}$ & $M_{25}$ & 1 & $(\crep{3},\rep{1})_{1/3}$ & $(\rep{1},\rep{1},\rep{1},\rep{1},\rep{1})$ & $-20$ & $8$ & $-20$ & $-16$ & $-8$ & $24$ & $0$ & $2$ \\
$T_{2}$ & $\bar d_{4}$ & $M_{26}$ & 1 & $(\crep{3},\rep{1})_{1/3}$ & $(\rep{2},\rep{1},\rep{1},\rep{1},\rep{1})$ & $28$ & $-8$ & $-4$ & $0$ & $-8$ & $24$ & $0$ & $18$ \\
$T_{2}$ & $s_{3}^{0}$ & $M_{27}$ & 1 & $(\rep{1},\rep{1})_{0}$ & $(\rep{1},\rep{1},\rep{1},\rep{1},\rep{1})$ & $12$ & $-24$ & $12$ & $16$ & $-8$ & $24$ & $4$ & $2$ \\
$T_{2}$ & $s_{4}^{0}$ & $M_{28}$ & 1 & $(\rep{1},\rep{1})_{0}$ & $(\rep{1},\rep{1},\rep{1},\rep{1},\rep{1})$ & $12$ & $8$ & $-20$ & $16$ & $-8$ & $24$ & $6$ & $2$ \\
$T_{2}$ & $s_{5}^{0}$ & $M_{29}$ & 1 & $(\rep{1},\rep{1})_{0}$ & $(\rep{1},\rep{1},\rep{1},\rep{1},\rep{1})$ & $12$ & $8$ & $-20$ & $16$ & $-8$ & $24$ & $6$ & $18$ \\
$T_{2}$ & $s_{6}^{0}$ & $M_{30}$ & 1 & $(\rep{1},\rep{1})_{0}$ & $(\rep{1},\rep{1},\rep{1},\rep{1},\rep{1})$ & $12$ & $8$ & $12$ & $-16$ & $-8$ & $24$ & $8$ & $2$ \\
$T_{2}$ & $s_{7}^{0}$ & $M_{31}$ & 1 & $(\rep{1},\rep{1})_{0}$ & $(\rep{1},\rep{1},\rep{1},\rep{1},\rep{1})$ & $12$ & $8$ & $12$ & $-16$ & $-8$ & $24$ & $8$ & $18$ \\
$T_{2}$ & $s_{8}^{0}$ & $M_{32}$ & 1 & $(\rep{1},\rep{1})_{0}$ & $(\rep{1},\rep{1},\rep{1},\rep{1},\rep{1})$ & $12$ & $8$ & $12$ & $-16$ & $56$ & $-40$ & $0$ & $18$ \\
$T_{2}$ & $\bar e_{2}$ & $M_{33}$ & 1 & $(\rep{1},\rep{1})_{1}$ & $(\rep{1},\rep{1},\rep{1},\rep{1},\rep{1})$ & $12$ & $-24$ & $-20$ & $-16$ & $-8$ & $24$ & $2$ & $2$ \\
$T_{2}$ & $f_{5}^{0}$ & $M_{34}$ & 1 & $(\rep{1},\rep{1})_{0}$ & $(\rep{1},\rep{1},\rep{1},\rep{1},\rep{2})$ & $12$ & $-24$ & $12$ & $16$ & $-8$ & $24$ & $0$ & $30$ \\
$T_{2}$ & $f_{6}^{0}$ & $M_{35}$ & 1 & $(\rep{1},\rep{1})_{0}$ & $(\rep{1},\rep{1},\rep{1},\rep{1},\rep{2})$ & $12$ & $8$ & $-20$ & $16$ & $-8$ & $24$ & $2$ & $30$ \\
$T_{2}$ & $f_{7}^{0}$ & $M_{36}$ & 1 & $(\rep{1},\rep{1})_{0}$ & $(\rep{1},\rep{1},\rep{1},\rep{1},\rep{2})$ & $12$ & $8$ & $12$ & $-16$ & $-8$ & $24$ & $4$ & $14$ \\
$T_{2}$ & $f_{8}^{0}$ & $M_{37}$ & 1 & $(\rep{1},\rep{1})_{0}$ & $(\rep{1},\rep{1},\rep{1},\rep{2},\rep{1})$ & $12$ & $-24$ & $12$ & $16$ & $-8$ & $24$ & $0$ & $30$ \\
$T_{2}$ & $f_{9}^{0}$ & $M_{38}$ & 1 & $(\rep{1},\rep{1})_{0}$ & $(\rep{1},\rep{1},\rep{1},\rep{2},\rep{1})$ & $12$ & $8$ & $-20$ & $16$ & $-8$ & $24$ & $2$ & $30$ \\
$T_{2}$ & $f_{10}^{0}$ & $M_{39}$ & 1 & $(\rep{1},\rep{1})_{0}$ & $(\rep{1},\rep{1},\rep{1},\rep{2},\rep{1})$ & $12$ & $8$ & $12$ & $-16$ & $-8$ & $24$ & $4$ & $14$ \\
$T_{2}$ & $f_{11}^{0}$ & $M_{40}$ & 1 & $(\rep{1},\rep{1})_{0}$ & $(\rep{2},\rep{1},\rep{1},\rep{1},\rep{1})$ & $-36$ & $-8$ & $-4$ & $0$ & $-8$ & $24$ & $4$ & $18$ \\
$T_{2}$ & $f_{12}^{0}$ & $M_{41}$ & 1 & $(\rep{1},\rep{1})_{0}$ & $(\rep{2},\rep{1},\rep{1},\rep{1},\rep{2})$ & $-36$ & $-8$ & $-4$ & $0$ & $-8$ & $24$ & $0$ & $14$ \\
$T_{2}$ & $f_{13}^{0}$ & $M_{42}$ & 1 & $(\rep{1},\rep{1})_{0}$ & $(\rep{2},\rep{1},\rep{1},\rep{2},\rep{1})$ & $-36$ & $-8$ & $-4$ & $0$ & $-8$ & $24$ & $0$ & $14$ \\
$T_{2}$ & $\ell_{3}$ & $M_{43}$ & 1 & $(\rep{1},\rep{2})_{-1/2}$ & $(\rep{1},\rep{1},\rep{1},\rep{1},\rep{1})$ & $-36$ & $24$ & $-4$ & $0$ & $-8$ & $24$ & $0$ & $18$ \\
$T_{2}$ & $\ell_{4}$ & $M_{44}$ & 1 & $(\rep{1},\rep{2})_{-1/2}$ & $(\rep{2},\rep{1},\rep{1},\rep{1},\rep{1})$ & $12$ & $8$ & $12$ & $16$ & $-8$ & $24$ & $0$ & $2$ \\
$T_{2}$ & $q_{3}$ & $M_{45}$ & 1 & $(\rep{3},\rep{2})_{1/6}$ & $(\rep{1},\rep{1},\rep{1},\rep{1},\rep{1})$ & $-4$ & $-8$ & $-4$ & $0$ & $-8$ & $24$ & $2$ & $18$ \\
\addlinespace[2.5pt]
$T_{4}$ & $\bar d_{5}$ & $M_{46}$ & 1 & $(\crep{3},\rep{1})_{1/3}$ & $(\rep{1},\rep{1},\rep{1},\rep{1},\rep{1})$ & $-8$ & $-16$ & $-8$ & $0$ & $48$ & $-16$ & $0$ & $16$ \\
$T_{4}$ & $s_{9}^{0}$ & $M_{47}$ & 1 & $(\rep{1},\rep{1})_{0}$ & $(\rep{1},\rep{1},\rep{1},\rep{1},\rep{1})$ & $24$ & $-16$ & $24$ & $0$ & $-16$ & $48$ & $0$ & $16$ \\
$T_{4}$ & $s_{10}^{0}$ & $M_{48}$ & 1 & $(\rep{1},\rep{1})_{0}$ & $(\rep{1},\rep{1},\rep{1},\rep{1},\rep{1})$ & $24$ & $-16$ & $24$ & $0$ & $48$ & $-16$ & $0$ & $24$ \\
$T_{4}$ & $s_{11}^{0}$ & $M_{49}$ & 1 & $(\rep{1},\rep{1})_{0}$ & $(\rep{1},\rep{1},\rep{1},\rep{1},\rep{1})$ & $24$ & $16$ & $-8$ & $0$ & $-16$ & $48$ & $4$ & $16$ \\
$T_{4}$ & $s_{12}^{0}$ & $M_{50}$ & 1 & $(\rep{1},\rep{1})_{0}$ & $(\rep{1},\rep{1},\rep{1},\rep{1},\rep{1})$ & $24$ & $16$ & $-8$ & $0$ & $-16$ & $48$ & $4$ & $24$ \\
$T_{4}$ & $s_{13}^{0}$ & $M_{51}$ & 1 & $(\rep{1},\rep{1})_{0}$ & $(\rep{1},\rep{1},\rep{1},\rep{1},\rep{1})$ & $24$ & $16$ & $-8$ & $0$ & $48$ & $-16$ & $4$ & $24$ \\
$T_{4}$ & $f_{14}^{0}$ & $M_{52}$ & 1 & $(\rep{1},\rep{1})_{0}$ & $(\rep{1},\rep{1},\rep{6},\rep{1},\rep{1})$ & $24$ & $16$ & $-8$ & $0$ & $-16$ & $-16$ & $0$ & $24$ \\
$T_{4}$ & $\ell_{5}$ & $M_{53}$ & 1 & $(\rep{1},\rep{2})_{-1/2}$ & $(\rep{1},\rep{1},\rep{1},\rep{1},\rep{1})$ & $-24$ & $0$ & $8$ & $16$ & $-16$ & $48$ & $0$ & $24$ \\
\addlinespace[2.5pt]
$T_{6}$ & $\bar d_{6}$ & $M_{54}$ & 1 & $(\crep{3},\rep{1})_{1/3}$ & $(\rep{1},\rep{1},\rep{1},\rep{1},\rep{1})$ & $4$ & $-8$ & $4$ & $-16$ & $40$ & $8$ & $2$ & $22$ \\
$T_{6}$ & $s_{14}^{0}$ & $M_{55}$ & 1 & $(\rep{1},\rep{1})_{0}$ & $(\rep{1},\rep{1},\rep{1},\rep{1},\rep{1})$ & $36$ & $-8$ & $4$ & $16$ & $-24$ & $-56$ & $0$ & $6$ \\
$T_{6}$ & $s_{15}^{0}$ & $M_{56}$ & 1 & $(\rep{1},\rep{1})_{0}$ & $(\rep{1},\rep{1},\rep{1},\rep{1},\rep{1})$ & $36$ & $-8$ & $4$ & $16$ & $40$ & $8$ & $4$ & $6$ \\
$T_{6}$ & $s_{16}^{0}$ & $M_{57}$ & 1 & $(\rep{1},\rep{1})_{0}$ & $(\rep{1},\rep{1},\rep{1},\rep{1},\rep{1})$ & $36$ & $24$ & $4$ & $-16$ & $40$ & $8$ & $0$ & $6$ \\
$T_{6}$ & $f_{15}^{0}$ & $M_{58}$ & 1 & $(\rep{1},\rep{1})_{0}$ & $(\rep{1},\rep{1},\rep{1},\rep{1},\rep{2})$ & $36$ & $-8$ & $4$ & $16$ & $40$ & $8$ & $0$ & $26$ \\
$T_{6}$ & $f_{16}^{0}$ & $M_{59}$ & 1 & $(\rep{1},\rep{1})_{0}$ & $(\rep{1},\rep{1},\rep{1},\rep{2},\rep{1})$ & $36$ & $-8$ & $4$ & $16$ & $40$ & $8$ & $0$ & $26$ \\
$T_{6}$ & $f_{17}^{0}$ & $M_{60}$ & 1 & $(\rep{1},\rep{1})_{0}$ & $(\rep{2},\rep{1},\rep{1},\rep{1},\rep{1})$ & $-12$ & $8$ & $-12$ & $0$ & $-24$ & $-56$ & $0$ & $22$ \\
$T_{6}$ & $f_{18}^{0}$ & $M_{61}$ & 1 & $(\rep{1},\rep{1})_{0}$ & $(\rep{2},\rep{1},\rep{1},\rep{1},\rep{1})$ & $-12$ & $8$ & $-12$ & $0$ & $40$ & $8$ & $4$ & $22$ \\
$T_{6}$ & $f_{19}^{0}$ & $M_{62}$ & 1 & $(\rep{1},\rep{1})_{0}$ & $(\rep{2},\rep{1},\rep{1},\rep{1},\rep{2})$ & $-12$ & $8$ & $-12$ & $0$ & $40$ & $8$ & $0$ & $10$ \\
$T_{6}$ & $f_{20}^{0}$ & $M_{63}$ & 1 & $(\rep{1},\rep{1})_{0}$ & $(\rep{2},\rep{1},\rep{1},\rep{2},\rep{1})$ & $-12$ & $8$ & $-12$ & $0$ & $40$ & $8$ & $0$ & $10$ \\
$T_{6}$ & $\ell_{6}$ & $M_{64}$ & 1 & $(\rep{1},\rep{2})_{-1/2}$ & $(\rep{1},\rep{1},\rep{1},\rep{1},\rep{1})$ & $-12$ & $8$ & $20$ & $0$ & $40$ & $8$ & $2$ & $6$ \\
$T_{6}$ & $\bar\ell_{2}$ & $M_{65}$ & 1 & $(\rep{1},\rep{2})_{1/2}$ & $(\rep{1},\rep{1},\rep{1},\rep{1},\rep{1})$ & $-12$ & $-24$ & $-12$ & $0$ & $40$ & $8$ & $0$ & $6$ \\
$T_{6}$ & $d_{3}$ & $M_{66}$ & 1 & $(\rep{3},\rep{1})_{-1/3}$ & $(\rep{1},\rep{1},\rep{1},\rep{1},\rep{1})$ & $-28$ & $-8$ & $4$ & $16$ & $40$ & $8$ & $0$ & $22$ \\
\addlinespace[2.5pt]
$T_{8}$ & $\bar d_{7}$ & $M_{67}$ & 1 & $(\crep{3},\rep{1})_{1/3}$ & $(\rep{1},\rep{1},\rep{1},\rep{1},\rep{1})$ & $16$ & $0$ & $-16$ & $0$ & $-32$ & $-32$ & $0$ & $16$ \\
$T_{8}$ & $s_{17}^{0}$ & $M_{68}$ & 1 & $(\rep{1},\rep{1})_{0}$ & $(\rep{1},\rep{1},\rep{1},\rep{1},\rep{1})$ & $-48$ & $0$ & $-16$ & $0$ & $32$ & $32$ & $0$ & $0$ \\
$T_{8}$ & $s_{18}^{0}$ & $M_{69}$ & 2 & $(\rep{1},\rep{1})_{0}$ & $(\rep{1},\rep{1},\rep{1},\rep{1},\rep{1})$ & $48$ & $0$ & $16$ & $0$ & $-32$ & $-32$ & $0$ & $24$ \\
$T_{8}$ & $f_{21}^{0}$ & $M_{70}$ & 1 & $(\rep{1},\rep{1})_{0}$ & $(\rep{2},\rep{1},\rep{1},\rep{1},\rep{1})$ & $0$ & $-16$ & $0$ & $16$ & $-32$ & $-32$ & $0$ & $28$ \\
$T_{8}$ & $f_{22}^{0}$ & $M_{71}$ & 1 & $(\rep{1},\rep{1})_{0}$ & $(\rep{2},\rep{1},\rep{1},\rep{1},\rep{1})$ & $0$ & $-16$ & $0$ & $16$ & $32$ & $32$ & $0$ & $16$ \\
$T_{8}$ & $f_{23}^{0}$ & $M_{72}$ & 2 & $(\rep{1},\rep{1})_{0}$ & $(\rep{2},\rep{1},\rep{1},\rep{1},\rep{1})$ & $0$ & $16$ & $0$ & $-16$ & $-32$ & $-32$ & $0$ & $8$ \\
$T_{8}$ & $f_{24}^{0}$ & $M_{73}$ & 1 & $(\rep{1},\rep{1})_{0}$ & $(\rep{2},\rep{1},\rep{1},\rep{1},\rep{1})$ & $0$ & $16$ & $0$ & $-16$ & $32$ & $32$ & $0$ & $28$ \\
$T_{8}$ & $\ell_{7}$ & $M_{74}$ & 1 & $(\rep{1},\rep{2})_{-1/2}$ & $(\rep{1},\rep{1},\rep{1},\rep{1},\rep{1})$ & $0$ & $16$ & $0$ & $16$ & $-32$ & $-32$ & $0$ & $0$ \\
$T_{8}$ & $\ell_{8}$ & $M_{75}$ & 1 & $(\rep{1},\rep{2})_{-1/2}$ & $(\rep{1},\rep{1},\rep{1},\rep{1},\rep{1})$ & $0$ & $16$ & $0$ & $16$ & $32$ & $32$ & $0$ & $20$ \\
$T_{8}$ & $\bar\ell_{3}$ & $M_{76}$ & 2 & $(\rep{1},\rep{2})_{1/2}$ & $(\rep{1},\rep{1},\rep{1},\rep{1},\rep{1})$ & $0$ & $-16$ & $0$ & $-16$ & $32$ & $32$ & $0$ & $24$ \\
$T_{8}$ & $d_{4}$ & $M_{77}$ & 1 & $(\rep{3},\rep{1})_{-1/3}$ & $(\rep{1},\rep{1},\rep{1},\rep{1},\rep{1})$ & $-16$ & $0$ & $16$ & $0$ & $-32$ & $-32$ & $0$ & $20$ \\
$T_{8}$ & $d_{5}$ & $M_{78}$ & 2 & $(\rep{3},\rep{1})_{-1/3}$ & $(\rep{1},\rep{1},\rep{1},\rep{1},\rep{1})$ & $-16$ & $0$ & $16$ & $0$ & $32$ & $32$ & $0$ & $8$ \\
\addlinespace[2.5pt]
$T_{9}$ & $m_{1}$ & $M_{79}$ & 1 & $(\rep{1},\rep{2})_{0}$ & $(\rep{1},\rep{1},\crep{4},\rep{1},\rep{1})$ & $6$ & $-12$ & $6$ & $8$ & $-4$ & $-20$ & $0$ & $25$ \\
\addlinespace[2.5pt]
$T_{11}$ & $f_{4}^{-}$ & $M_{80}$ & 1 & $(\rep{1},\rep{1})_{-1/2}$ & $(\rep{1},\crep{4},\rep{1},\rep{1},\rep{1})$ & $-30$ & $12$ & $2$ & $8$ & $20$ & $-28$ & $0$ & $29$ \\
\addlinespace[2.5pt]
$T_{12}$ & $s_{19}^{0}$ & $M_{81}$ & 1 & $(\rep{1},\rep{1})_{0}$ & $(\rep{1},\rep{1},\rep{1},\rep{1},\rep{1})$ & $-24$ & $-16$ & $8$ & $0$ & $-48$ & $16$ & $4$ & $0$ \\
$T_{12}$ & $s_{20}^{0}$ & $M_{82}$ & 1 & $(\rep{1},\rep{1})_{0}$ & $(\rep{1},\rep{1},\rep{1},\rep{1},\rep{1})$ & $-24$ & $-16$ & $8$ & $0$ & $-48$ & $16$ & $4$ & $24$ \\
$T_{12}$ & $s_{21}^{0}$ & $M_{83}$ & 1 & $(\rep{1},\rep{1})_{0}$ & $(\rep{1},\rep{1},\rep{1},\rep{1},\rep{1})$ & $-24$ & $-16$ & $8$ & $0$ & $16$ & $-48$ & $4$ & $0$ \\
$T_{12}$ & $s_{22}^{0}$ & $M_{84}$ & 1 & $(\rep{1},\rep{1})_{0}$ & $(\rep{1},\rep{1},\rep{1},\rep{1},\rep{1})$ & $-24$ & $16$ & $-24$ & $0$ & $-48$ & $16$ & $0$ & $0$ \\
$T_{12}$ & $f_{25}^{0}$ & $M_{85}$ & 1 & $(\rep{1},\rep{1})_{0}$ & $(\rep{1},\rep{1},\rep{6},\rep{1},\rep{1})$ & $-24$ & $-16$ & $8$ & $0$ & $16$ & $16$ & $0$ & $0$ \\
$T_{12}$ & $f_{26}^{0}$ & $M_{86}$ & 1 & $(\rep{1},\rep{1})_{0}$ & $(\rep{2},\rep{1},\rep{1},\rep{1},\rep{1})$ & $24$ & $0$ & $-8$ & $16$ & $16$ & $-48$ & $0$ & $24$ \\
$T_{12}$ & $\bar\ell_{4}$ & $M_{87}$ & 1 & $(\rep{1},\rep{2})_{1/2}$ & $(\rep{1},\rep{1},\rep{1},\rep{1},\rep{1})$ & $24$ & $0$ & $-8$ & $-16$ & $-48$ & $16$ & $0$ & $24$ \\
$T_{12}$ & $\bar\ell_{5}$ & $M_{88}$ & 1 & $(\rep{1},\rep{2})_{1/2}$ & $(\rep{1},\rep{1},\rep{1},\rep{1},\rep{1})$ & $24$ & $0$ & $-8$ & $-16$ & $16$ & $-48$ & $0$ & $0$ \\
\addlinespace[2.5pt]
$T_{13}$ & $f_{5}^{-}$ & $M_{89}$ & 1 & $(\rep{1},\rep{1})_{-1/2}$ & $(\rep{1},\crep{4},\rep{1},\rep{1},\rep{1})$ & $-18$ & $-12$ & $14$ & $24$ & $12$ & $-4$ & $0$ & $3$ \\
$T_{13}$ & $f_{6}^{-}$ & $M_{90}$ & 1 & $(\rep{1},\rep{1})_{-1/2}$ & $(\rep{1},\crep{4},\rep{1},\rep{1},\rep{1})$ & $-18$ & $20$ & $14$ & $-8$ & $12$ & $-4$ & $2$ & $3$ \\
$T_{13}$ & $f_{4}^{+}$ & $M_{91}$ & 2 & $(\rep{1},\rep{1})_{1/2}$ & $(\rep{1},\crep{4},\rep{1},\rep{1},\rep{1})$ & $-18$ & $-12$ & $-18$ & $-8$ & $12$ & $-4$ & $3$ & $3$ \\
$T_{13}$ & $f_{7}^{-}$ & $M_{92}$ & 1 & $(\rep{1},\rep{1})_{-1/2}$ & $(\rep{1},\rep{1},\crep{4},\rep{1},\rep{1})$ & $-18$ & $20$ & $14$ & $-8$ & $-20$ & $28$ & $0$ & $3$ \\
$T_{13}$ & $f_{5}^{+}$ & $M_{93}$ & 1 & $(\rep{1},\rep{1})_{1/2}$ & $(\rep{1},\rep{1},\crep{4},\rep{1},\rep{1})$ & $-18$ & $-12$ & $-18$ & $-8$ & $-20$ & $28$ & $1$ & $3$ \\
$T_{13}$ & $f_{6}^{+}$ & $M_{94}$ & 1 & $(\rep{1},\rep{1})_{1/2}$ & $(\rep{1},\rep{1},\rep{4},\rep{1},\rep{1})$ & $-18$ & $-12$ & $-18$ & $-8$ & $-20$ & $-36$ & $0$ & $3$ \\
$T_{13}$ & $m_{2}$ & $M_{95}$ & 1 & $(\rep{1},\rep{2})_{0}$ & $(\rep{1},\crep{4},\rep{1},\rep{1},\rep{1})$ & $30$ & $4$ & $-2$ & $8$ & $12$ & $-4$ & $1$ & $3$ \\
\end{longtable}
\endgroup

{\small
\let\oldbib\thebibliography
\renewcommand{\thebibliography}[1]{\oldbib{#1}\setlength{\itemsep}{0.6pt}\setlength{\parsep}{0pt}}

\providecommand{\bysame}{\leavevmode\hbox to3em{\hrulefill}\thinspace}

}

\end{document}